\documentclass{article}
\usepackage{graphicx} 
\usepackage{amsmath}
\usepackage{amssymb}
\usepackage{amsthm, comment}
\usepackage[textsize=tiny]{todonotes}
\usepackage{tikz-cd}
\usepackage[a4paper, margin=1in]{geometry}
\usepackage{booktabs}
\usepackage{array}

\theoremstyle{definition}
\newtheorem{definition}{Definition}

\usepackage[style=ext-authoryear-comp,maxcitenames=2,uniquename=false,backend=biber,uniquelist=false,articlein=false]{biblatex}
\DeclareNameAlias{sortname}{family-given}

\usepackage{hyperref}
\usepackage[usenames,dvipsnames]{xcolor}

\colorlet{editbrown}{black}
\newcommand{\edit}[1]{{\color{editbrown}#1}}
\newenvironment{editblock}{\par\color{editbrown}}{\par}

\hypersetup{
	colorlinks=true,            
        breaklinks=true,
	linkcolor=Black,
	citecolor=MidnightBlue,
	urlcolor=MidnightBlue            
 }

\title{Functional Freedom as the Sequence of Cartan Characters}
\author{Matěj Krátký\footnote{University of Geneva, CH. matej.kratky@etu.unige.ch}~ \& James Read\footnote{University of Oxford, UK. james.read@philosophy.ox.ac.uk}}
\date{}

\begin{document}

\maketitle

\begin{abstract}
    We take up proposals from \textcite{Penrose2003,Penrose2004,Penrose2016} to cash out the notion of `functional freedom\edit{'}---a means of comparing the number of degrees of freedom of physical theories which `cuts finer' than Cantor's cardinals---in terms of the theory of exterior differential systems. We find that (1) one \emph{can} provide a plausible explication of the notion of functional freedom in these terms, but nevertheless (2) this does not obviate the rebuttals given by \textcite{Kratky_Read2024} to Penrose's critiques of string theory.
\end{abstract}

\tableofcontents
\newpage

\section{Introduction}\label{Sec Intro}

Roger Penrose has formulated a series of arguments against string theory that invoke the notion of \textit{functional freedom}: a means of comparing the number of degrees of freedom of physical theories which `cuts finer' than Cantor’s cardinals. The first arguments of this sort appeared in a collection of papers celebrating Stephen Hawking's 60\textsuperscript{th} birthday (\cite{Penrose2003}) and were subsequently extended and elaborated upon in Penrose's popular science books (\cite{Penrose2004,Penrose2016}). They have also recently attracted the attention of philosophers, and in particular were subjected to our own critique in \textcite{Kratky_Read2024}.

In this article, we argue that the notion of functional freedom, used by Roger Penrose in his various arguments against string theory, can be set on rigorous mathematical footing.
This vindicates Penrose's own suggestion that the notion can be rendered precise (\cite[endnote 16.18]{Penrose2004}), but also defuses the worries raised by Krátký and Read that functional freedom may be ill-defined (\cite[\S2.3]{Kratky_Read2024}). That being said, we go on to argue that, this fortification of the notion of functional freedom notwithstanding, the responses of \textcite{Kratky_Read2024} to Penrose's arguments against string theory still hold up.

The main contribution of this article, therefore, is a vindication of Penrose's (remarkable!) intuition that functional freedom can be rendered precise. Here is Penrose himself on this:
\begin{quote}
    I think that my own difficulty here is that I am ignorant of the appropriate body of mathematical theory, and rather than either (a) finding this body of theory and referring to it, or (b) working this theory out for myself, I have simply blundered along regarding the basic concept of FF as simply being ``obviously" correct! [...] But it seems clear to e $[\textit{sic}]$ that FF considerations can be made rigorous when stated in the appropriate way.\footnote{An excerpt from an e-mail to James Read from 6\textsuperscript{th} November 2023, 17:04.}
\end{quote}
In what follows, we'll take up and properly elaborate Penrose's passing suggestions that the ``appropriate way" in which to ``make rigorous'' the notion of functional freedom is to be found in the mathematics of exterior differential systems, and in particular in sequences of so-called Cartan characters.


The article is structured as follows. We begin in \S\ref{Sec FF Heuristically} by revisiting the heuristic notion of functional freedom that can be extracted from Penrose's writings. In \S\ref{Sec TestCases}, we collect in one place all the calculations of functional freedom of various theories that Penrose performs throughout his texts, only to compare them with the analysis of these theories using exterior differential systems in \S\ref{Sec Rigorously}. The necessary background on exterior differential systems will be given before that in \S\ref{Sec EDS}. The comparison between \S\ref{Sec TestCases} and \S\ref{Sec Rigorously} vindicates the thesis that \textit{functional freedom is fully encoded in the sequence of Cartan characters associated to the theory in question}. In \S\ref{Sec Arguments}, we consider the upshots that this more rigorous underpinning of functional freedom might have for Penrose's original arguments, finding that generally speaking his arguments against string theory still do not go through. We close in \S\ref{Sec Conclusion}. In Appendix \ref{SSec Jets}, we elaborate on some further \edit{mathematical} details.

\section{Functional Freedom Heuristically}\label{Sec FF Heuristically}
The purpose of this section is to set the stage for our discussion of Penrose's examples in \S\ref{Sec TestCases} by introducing---first in a heuristic way---the notion of functional freedom. However, since we already analysed Penrose's notion of functional freedom at length in \textcite[\S2]{Kratky_Read2024}, we will focus only on the essentials here. We will assume that we are working with a \textit{field theory}, understood as a physical theory formulated on a background smooth manifold $M$ together with a collection of fields $\phi_i$ that live on $M$. For now, we can understand each $\phi_i$ as a function from $M$ to an appropriate value space $F_i$ that we take to be a smooth manifold as well.

Roughly speaking, Penrose's functional freedom should be understood as a way in which to quantify the size of a solution space of a field theory that `cuts finer' than Cantor's cardinals. In fact, Penrose explicitly states that Cantor's cardinals are too coarse-grained for the comparisons that Penrose wants to make (\cite[\S16.7]{Penrose2004}). Moreover, in \textcite[p.~4 and \textit{in passim}]{Kratky_Read2024}, we distinguished between \textit{kinematical functional freedom} (KFF) and \textit{dynamical functional freedom} (DFF), where the former quantifies the size of the solution space ignoring dynamics while the latter takes dynamics into account. Without further ado, let us introduce the central intuition behind Penrose's heuristic understanding of functional freedom: combinatorial counting of field configurations on discrete manifolds.

Penrose's calculations of functional freedom typically begin by considering finite and discretized versions of the manifolds $M$ and $F_i$. Suppose that in this finite discretization $M$ has $N^d$ points, where $d$ stands for the dimension of $M$, and that $F_i$ has $K^{c_i}$ points, where $c_i$ stands for the dimension of $F_i$. We can now imagine populating each of the $N^d$ points of discrete $M$ with a field value taken from $F_i$ for all $i$. A simple combinatorial argument then yields the number of field configurations
\begin{equation}
    \prod_{i} (K^{c_i})^{N^d} = K^{\left(\sum_i c_i\right) N^d},
\end{equation}
where the index $i$ ranges over all the fields of the field theory in question. In the continuum limit, the above procedure breaks down, but Penrose would introduce the formal expression
\begin{equation}
    \infty^{\left(\sum_i c_i\right) \infty^d}
\end{equation}
to denote the functional freedom of the original field theory. The counting procedure is therefore clearly just a heuristic and not a rigorous mathematical concept. We can, however, summarize this heuristic prescription for obtaining KFF via the following steps:
\begin{enumerate}
        \item Count the dimension $d$ of the background manifold $M$. This is the number of independent variables of the theory in question.
        \item Count the total number $c$ of dependent variables of the theory in question.
        \item The KFF of the theory is $\infty^{c\infty^d}$.
\end{enumerate}
The above counting procedure relies on the assumption that the field values at various points are independent of one another. Hence, it captures only the \textit{kinematical} sense of functional freedom. To capture the \textit{dynamical} sense the counting procedure must be adapted to specific cases.

In \textcite{Kratky_Read2024}, we pondered at length the question of how dynamical functional freedom can best be defined. Our discussion of Penrose's examples suggested that one should consider the initial value formulation of a theory and proceed from there. We will revisit this approach in \S\ref{Sec TestCases} where we collect Penrose's examples. In light of this, we suggested that the lower exponent of dynamical functional freedom be defined via the degree-of-freedom counting procedure available in the constrained Hamiltonian formulation (\cite[pp.~29--31]{Hennaux_Teitelboim1992}). On this counting procedure, the number of physical degrees of freedom $c$ is given by the formula
\begin{equation}\label{Eqn DOF}
    2c = 2n - |\mathcal{S}| - 2|\mathcal{F}|,
\end{equation}
where $n$ is the total number of canonical variables, $\mathcal{S}$ is the set of second-class constraints, and $\mathcal{F}$ is the set of first-class constraints. The heuristic prescription for obtaining DFF can be therefore summarized via the following steps:
\begin{enumerate}
    \item Find an initial value formulation of the theory in question.
    \item Count the number of independent variables $d$ parametrizing the initial value surface.
    \item Find the Hamiltonian formulation of the theory in question and subtract the number of constraints---as per the counting procedure of Hennaux and Teitelboim---from the dimension of the phase space. One arrives at a number $2c$.
    \item The DFF of the theory is then $\infty^{c\infty^d}$.
\end{enumerate}

Remarkably, it turns out that in the framework of exterior differential systems (`EDS framework'), which we present below, the DFF of a theory can be defined independently of the initial-value or Hamiltonian formulations of the theory. Moreover, exterior differential systems facilitate a fully rigorous definition of functional freedom, where `rigorous' is understood in the sense of the mathematical standard employed in differential geometry.

\textcite[endnote 16.17, p.\ 381]{Penrose2004} attributes the above notation for functional freedom to Wheeler (cf. \cite[pp.\ 37--40 and pp.\ 43--44]{Wheeler1962} and \cite[67]{Wheeler1960}).
Moreover, he makes the following observations that all turn out to be vindicated by some general properties of exterior differential systems. First, Penrose observes that the exponent in functional freedom expressions can, more generally, be a polynomial $p(\infty)$ (\cite[pp.~188--189]{Penrose2003} and \cite[endnote 16.18]{Penrose2004}). We will see that this is consistent with the fact that Cartan characters form a sequence of integers. Second, he notes that only the highest order exponent is `invariant' in a sense made precise by Cartan (see, e.g., \cite[189]{Penrose2003}). This is consistent with the persistent claims in the literature that the final Cartan character is invariant.\footnote{\edit{The final non-zero Cartan character, together with its index, is unchanged when the same equations are described by a different exterior differential system (e.g.,\ on a higher jet bundle). The lower Cartan characters are not unchanged in this way. See \S\ref{SSec Characters}.}} Finally, Penrose points out that functional freedom calculations are always local in the sense that they are insensitive to global topological constraints on the solution space (\cite[190]{Penrose2003}). As such, our discussion in what follows proceeds on sufficiently small neighbourhoods and does not settle global extension, topology, or boundary conditions.


\section{Test Cases}\label{Sec TestCases}
In order to evaluate whether our account of functional freedom is a successful vindication of Penrose's ideas, in \S\ref{Sec Rigorously} we are going to test it against examples from Penrose's writings. Thus, for future reference, we collect here all the examples and derivations in one place and explain how they work. We allow ourselves to be exegetical in the sense that we sometimes step beyond the strict contents of Penrose's writing and attempt to fill in some missing steps in the derivations. These interpretive steps are always done with reference to the heuristic understanding of functional freedom articulated in \S\ref{Sec FF Heuristically}. So, even though Penrose did not explicitly carry out many of the calculations given below, he certainly \textit{would have} carried them out on demand.

Across Penrose's writings, we find the following results for functional freedom of physical theories:
\begin{enumerate}
    \item $\infty^{2\infty^3}$ for the wave equation in $(3+1)$-dimensions and the \textit{incorrect} result $\infty^{1\infty^3}$ for the same theory with respect to a different initial-value surface: the future light cone (\cite[187--188]{Penrose2003});
    \item $\infty^{2\infty^1}$ for the heat equation in $(1+1)$-dimensions and the \textit{incorrect} result $\infty^{1\infty^1}$ for the same theory with respect to a different initial-value surface: \edit{the initial-time line $t=0$} (\cite[188]{Penrose2003});
    \item $\infty^{4\infty^3}$ for source-free Maxwell electromagnetism in $(3+1)$-dimensions (\cite[186]{Penrose2003}; \cite[p.~581 and p.~883]{Penrose2004});
    \item $\infty^{(n+1)(n-2)\infty^n}$ for vacuum general relativity---i.e. Ricci flatness---in $(n+1)$-dimensions (\cite[189]{Penrose2003}) and, in particular, $\infty^{4\infty^3}$ for the case $n=3$ (\cite[186]{Penrose2003}; \cite[883]{Penrose2004}), $\infty^{10\infty^4}$ for the case $n=4$ (\cite[883]{Penrose2004}), and $\infty^{70\infty^9}$ for the case $n=9$ (\cite[189]{Penrose2003}; \cite[897]{Penrose2004});
    \item $\infty^{P\infty^n}$, where $P$ is an integer, for the state of a single quantum particle in $(n+1)$-dimensions (\cite[921]{Penrose2004}) and, in particular, $\infty^{2\infty^3}$ for the case $n=3$ (\cite[580--581]{Penrose2004});
    \item $\infty^{2\infty^{3n}}$ for the kinematic functional freedom of non-relativistic quantum mechanics of $n$ particles, as well as the \textit{incorrect} result $\infty^{2n\infty^3}$ that would obtain in case we describe this system with $n$ independent wavefunctions (\cite[581]{Penrose2004});
    \item \(\infty^{a\infty^1}\), for some positive integer \(a\), for string excitations in Penrose’s schematic worldsheet description, including \(\infty^{24\infty^1}\) for a single chiral bosonic sector \parencite[§1.9, pp. 62–65]{Penrose2016}. Penrose distinguishes these worldsheet counts from the ambient-spacetime estimates \(\infty^{b\infty^9}\) and \(\infty^{c\infty^{25}}\), where \(b\) and \(c\) are positive integers, which he associates with the ten- and twenty-six-dimensional descriptions discussed in connection with heterotic strings \parencite[p.\ 64]{Penrose2016}.
    \item $\infty^{M\infty^9}$ and $\infty^{E\infty^3}$, where $M$ and $E$ are integers, for the two sides of the AdS-CFT correspondence (\cite[199]{Penrose2003}; \cite[921]{Penrose2004}).
    \item $\infty^{M\infty^4}$, where $M$ is an integer, for a world confined to a $(3+1)$-dimensional D-brane embedded in a larger and higher-dimensional string theoretic spacetime (\cite[925]{Penrose2004}).
\end{enumerate}
We now proceed with the derivations in the above order.

\subsection{Wave Equation in $(3+1)$-Dimensions}\label{SSec Wave}
Consider the wave equation in three-dimensional Euclidean space with spatial coordinates $(x,y,z)$ and additional temporal coordinate $t$. The solution space to this equation consists of functions $\varphi$ that satisfy
\begin{align}\label{Eqn Wave}
    \Box\varphi = 0, && \text{where} && \Box = \frac{\partial^2}{\partial t^2}-\frac{\partial^2}{\partial x^2}-\frac{\partial^2}{\partial y^2}-\frac{\partial^2}{\partial z^2}.
\end{align}
According to Penrose, the functional freedom of this theory is $\infty^{2\infty^3}$. This result is obtained by selecting a spacelike initial-value surface $t=0$, specifying the values of $\varphi$ and $\partial_t\varphi$ on this hypersurface, and evolving into the future.
Since two functions of three variables are needed to pick out a solution, the functional freedom is indeed $\infty^{2\infty^{3}}$. In \S\ref{Sec Rigorously}, we will confirm that this is the correct answer that can be obtained from the associated exterior differential system and that, more generally, the functional freedom of the wave equation in $(n+1)$-dimensions is $\infty^{2\infty^n}$. Notice also that the functional freedom of this equation is typically taught in \textit{undergraduate physics courses}. Many students learn and are taught to derive the fact that \edit{the general solution to the wave equation in one spatial dimension is a superposition of two waves, one left-travelling and one right-travelling. Two functions of one variable are therefore needed to specify a solution, and the functional freedom is $\infty^{2\infty^1}$; the count $\infty^{2\infty^3}$ is the analogue of this in three spatial dimensions.}

Penrose's discussion of the wave equation contains another interesting observation. Had we chosen a different initial-value surface---the future-directed light-cone---we would have arrived at a different answer, $\infty^{1\infty^3}$. This is because only one function of three variables is sufficient to pose the initial-value problem in this case.\footnote{The light cone is characteristic for the wave operator, so the field value and a transverse derivative cannot be prescribed independently in the manner available on a spacelike Cauchy surface.} However, Penrose doesn't explain how his heuristic procedure can distinguish between initial-value surfaces that give correct results and the ones that don't.

\subsection{Heat Equation in $(1+1)$-Dimensions}\label{SSec Heat}
Consider the heat equation in one-dimensional Euclidean space coordinatized by $x$ and an additional temporal coordinate $t$. The solution space to this equation consists of functions $\varphi$ that satisfy
\begin{align}\label{Eqn Heat}
    \frac{\partial\varphi}{\partial t}=\frac{\partial^2\varphi}{\partial x^2}.
\end{align}
According to Penrose, the functional freedom of this theory is $\infty^{2\infty^1}$ (\cite[188]{Penrose2003}). However, by analogy with \S\ref{SSec Wave}, one might be misled into thinking that the functional freedom is actually $\infty^{1\infty^1}$ through an incorrect choice of the initial-value surface. \edit{On the one hand, one can work with the line $x=0$. This gives one the freedom to specify independently both $\varphi$ and $\partial\varphi/\partial x$ as functions of $t$ along this line, and then to use equation (\ref{Eqn Heat}), read as $\partial_x^2\varphi=\partial_t\varphi$, to evolve those data sideways in $x$. This yields the functional freedom of $\infty^{2\infty^1}$. On the other hand, one can work with the line $t=0$. Seemingly, this gives one the freedom to choose only $\varphi$ as a function of $x$, and to evolve this datum into the future with the help of (\ref{Eqn Heat}). This procedure yields the functional freedom of $\infty^{1\infty^1}$.}

\begin{editblock}
The second count is, of course, the physically familiar one, and it may seem strange that it should be incorrect: surely an initial distribution of temperature suffices to determine the subsequent evolution? It does, but \emph{only once supplemented with further, non-local information}: it is this further information that the count $\infty^{2\infty^1}$ registers. For a rod of finite length one must prescribe, in addition to the initial temperature, the temperature (or the heat flux) at each of its two ends at all later times: two further functions of $t$. For an infinite rod one must instead restrict the growth of $\varphi$ as $|x|\to\infty$; absent such a restriction, there are non-trivial solutions that vanish identically at $t=0$ (\cite{Tychonoff1935}; \cite[ch.~7]{John1982}). Either way, the initial temperature on an interval does not by itself fix the temperature anywhere at any later time: heat propagates at infinite speed and may flow in from outside the interval. Functional freedom, however, is a local notion (\S\ref{Sec FF Heuristically}): it concerns the solutions on a neighbourhood of a point, where no boundary or growth conditions are available. And locally the two lines are not on a par. The lines $t=\text{const}$ are \emph{characteristic} for the heat equation, so the Cauchy--Kovalevskaya theorem does not apply to them (\cite{Kowalevsky1875}; \cite[ch.~1]{Folland1995}),
and the initial temperature cannot be chosen freely. The line $x=0$, by contrast, is non-characteristic, and \emph{every} pair of analytic functions $\bigl(\varphi(0,t),\partial_x\varphi(0,t)\bigr)$ determines a unique local analytic solution. Unfortunately, Penrose once again does not explain how his heuristic procedure should tell apart these initial-value surfaces. We will see in \S\ref{SSec Heat-Rig} that the framework of exterior differential systems does: the pathological surfaces are those that give rise to integral flags which fail to be \emph{regular} in the sense of \S\ref{SSec Characters}.
\end{editblock}

\subsection{Vacuum Maxwell Equations in $(3+1)$-Dimensions}\label{SSec Maxwell}
Consider the vacuum Maxwell theory in four-dimensional Minkowski spacetime. Moreover, focus on its non-covariant formulation that employs a split between the electric and magnetic field. The solution space of this theory consists of vector functions $\mathbf{E}$ and $\mathbf{B}$ that satisfy the Maxwell equations
\begin{align}
    \nabla\cdot\mathbf{E} &= 0, &
    \nabla\cdot\mathbf{B} &= 0, \label{Eqn Maxwell1} \\
    \nabla\times\mathbf{E} &= -\frac{\partial\mathbf{B}}{\partial t}, &
    \nabla\times\mathbf{B} &= \frac{\partial\mathbf{E}}{\partial t}. \label{Eqn Maxwell2}
\end{align}
The functional freedom of this theory is discussed at length in \textcite{Kratky_Read2024} and by Penrose on various occasions (e.g.\ \cite[Appendix A.2, p.\ 404]{Penrose2016}). Let us recall the gist of the argument. The KFF of this theory is clearly $\infty^{6\infty^4}$, since one must populate four-dimensional spacetime with two three-component vector fields. To determine the DFF of this theory, we consider a three-dimensional spacelike hypersurface $\Sigma$ in Minkowski spacetime which, for simplicity, can be the $t=0$ hypersurface. Specifying values of $\textbf{E}$ and $\textbf{B}$ on $\Sigma$, we can use equations (\ref{Eqn Maxwell2}) to solve the initial value problem yielding values of the fields on future hypersurfaces. This would seem to decrease the DFF from $\infty^{6\infty^4}$ to $\infty^{6\infty^3}$ since $\Sigma$ is three-dimensional. However, one must exercise further care when specifying the values of $\textbf{E}$ and $\textbf{B}$ on $\Sigma$ since the two constraint equations (\ref{Eqn Maxwell1}) must be satisfied on $\Sigma$. This further decreases the DFF to $\infty^{4\infty^3}$.

One of the complaints we raised in \textcite{Kratky_Read2024} regarding the above derivation is that it is insensitive to gauge degrees of freedom, thereby committing one to a \textit{reductive} interpretation of gauge theory. In \S\ref{SSec MaxwellRig}, we will see that we can write down different exterior differential systems that \textit{are} sensitive to the gauge degrees of freedom and also ones that \textit{are not}. This shows that one can make sense of functional freedom calculations without taking a definitive stance on the interpretation of gauge theory---clearly a good outcome for Penrose.

\subsection{Vacuum General Relativity in $(n+1)$-Dimensions}\label{SSec GR}
According to Penrose, the DFF of four-dimensional vacuum general relativity is the same as the DFF of four-dimensional classical electromagnetism calculated above, i.e., $\infty^{4\infty^3}$ (\cite[186]{Penrose2003}). However, the arguments leading to this number are not presented explicitly in Penrose's texts. We will attempt to reconstruct them here.

The initial-value formulation of general relativity \parencite{Poisson2004, Wald1984} is given by an ordered triple $(\Sigma, h_{ab}, K_{ab})$ where $\Sigma$ is a three-dimensional differential manifold and $h_{ab}$ and $K_{ab}$ two symmetric tensor fields on $\Sigma$ that, as the notation suggests, can be interpreted as the induced metric and the second fundamental form on the hypersurface $\Sigma$ embedded in the full four-dimensional spacetime. The full four-dimensional metric has ten independent components, so the KFF of vacuum general relativity is $\infty^{10\infty^4}$. However, as in the electromagnetic case, there are constraint equations that further decrease the functional freedom of the theory when dynamics are imposed. First, note that the symmetric tensor fields have in total twelve independent components that are to be specified on a three-dimensional hypersurface, which would seem to decrease the functional freedom to $\infty^{12\infty^3}$. For reasons that we won't go into here, $h_{ab}$ and $K_{ab}$ are further subject to the following constraint equations
\begin{align}
    ^3R+K^2-K^{ab}K_{ab}&=0, \label{Eqn GR1} \\
    K^b_{a|b}-K_{,a}&=0. \label{Eqn GR2}
\end{align}
Here $^3R$ is the \edit{Ricci scalar of the three-dimensional metric} on $\Sigma$, and `$|$' and `$,$' denote covariant and coordinate differentiation on $\Sigma$, respectively. The four constraint equations decrease the functional freedom further to $\infty^{8\infty^3}$; however, there is one additional factor in play that further decreases the functional freedom. This factor is the diffeomorphism invariance of general relativity. Since diffeomorphic solutions of general relativity are often said to be representationally equivalent, we should further subtract four degrees of freedom to account for this. (The subtraction of four degrees of freedom corresponds to the freedom of choosing the four coordinate functions on spacetime, e.g.\ by choosing the harmonic coordinate condition.) Therefore, the DFF of vacuum general relativity is $\infty^{4\infty^3}$, in agreement with Penrose. We recognize that the argument is rather hand-wavy; however, it yields the correct result and a more rigorous calculation will be reported below.


\subsection{Non-Relativistic Quantum Mechanics of $n$ Particles in $d$ Dimensions}\label{SSec QM}
Consider $n$ quantum mechanical particles moving in $d$-dimensional Euclidean space. We describe this system by a wavefunction $\psi$, which is a complex function of $dn+1$ variables, where one of the variables is time $t$. The system then evolves according to the time-dependent Schrödinger equation
\begin{align}\label{Eqn Schrodinger}
    i\hbar\frac{\partial\psi}{\partial t} = H\psi,
\end{align}
where $H$ is the Hamiltonian operator acting on the wavefunction.

Choosing a slice of constant time, the familiar combinatorial argument then yields the functional freedom of $\infty^{2\infty^{dn}}$ with $\infty^{2\infty^{3n}}$ as a special case in three-dimensional Euclidean space. Choice of this function then serves as an initial value for the full dynamical problem. Penrose observes that the functional freedom of this description is ``stupendously larger'' (\cite[581]{Penrose2004}) than the functional freedom that we get when we describe the same system (incorrectly) with $n$ wavefunctions of $d$ variables. Moreover, he notes that the lower exponent can be increased by adding internal degrees of freedom such as spin (\cite[921]{Penrose2004}).

\subsection{String Theory and AdS-CFT Correspondence Estimates}
We have already discussed the FF estimates of string theory and of the two sides of the AdS-CFT correspondence at length in \textcite{Kratky_Read2024}. We therefore give only a quick summary here. The logic is virtually the same as in the other examples. Recall that bosonic string theory is canonically formulated as a \textit{worldsheet theory} in ambient 26-dimensional target space. ``Worldsheet theory'' means that the dimensions of the target space are treated as dynamical fields on the two-dimensional worldsheet of the string, giving rise to functional freedom of $\infty^{a\infty^1}$ for some constant $a$. On the other hand, from the perspective of the target space itself, we must consider a twenty-five-dimensional hypersurface for the initial value problem and so the functional freedom would seem to be something like $\infty^{c\infty^{25}}$ for some integer $c$. In superstring theory, the target space is 10-dimensional which changes the estimate to $\infty^{d\infty^9}$ for some integer $d$. As for the AdS-CFT correspondence estimates, these are obtained by a similar heuristic argument. The AdS side is formulated on a 10-dimensional spacetime whereas the CFT side on a 4 dimensional spacetime. The initial-value surfaces in these two spaces are therefore, respectively, 9- and 3-dimensional, giving $\infty^{M\infty^9}$ and $\infty^{E\infty^3}$ for some integers $M$ and $E$ as the relevant functional freedoms.

\section{The Theory of Exterior Differential Systems}\label{Sec EDS}
The purpose of this section is to introduce the necessary technical background for our rigorous treatment of functional freedom in \S\ref{Sec Rigorously}. The theory of exterior differential systems (EDS), which we present in this section in basic terms, goes back to Cartan's seminal work on the geometry of differential equations (\cite{Cartan1945}). While Cartan's book has not yet been officially translated from French into English, there are also many excellent English sources on this field (especially \cite{Bryant1991} and \cite{IveyLandsberg2016}).\footnote{The interested reader should also consult the notes by \textcite{Bryant1999,Bryant2014} as well as the works by \textcite{McKay2019,McKay2020}. While there exists no published English translation of Cartan's \textit{Les Systèmes Différentiels Extérieurs et leurs Applications Géometriques}, there exists an unpublished English translation of this text by Mehdi Nadjafikhah (\cite{Cartan2013}).}

In \S\ref{SSec Ideal}, we begin by defining exterior differential systems, the related notion of a differential ideal, and integral submanifolds. In \S\ref{SSec Characters}, we introduce integral elements, polar spaces, flags, and, most importantly, Cartan characters. These will turn out to be very closely related to Penrose's functional freedom. (Although its contents are not strictly speaking necessary for our narrative, in Appendix \ref{SSec Jets} we provide background on the theory of jet bundles in connection with exterior differential systems.) Throughout this section, mathematical notions are introduced and motivated using an elementary example of two first-order ordinary differential equations. While the physical significance of this example is not substantial, focussing on such an elementary case should help to make the mathematical ideas explicit and easily comprehensible.

\subsection{Exterior Differential Systems and Integral Manifolds}\label{SSec Ideal}
The motivation behind exterior differential systems is to provide a geometrical understanding of ordinary and partial differential equations. As it turns out, all the relevant information about an ODE and PDE can be represented in a collection of geometrical objects and we will see soon more explicitly what these objects are and how to construct them from a given system of differential equations. As mentioned above, throughout this section we will refer to an elementary example of a system of differential equations: a system of two ordinary differential equations. Discussion of this example will motivate many of the definitions that follow.

Let us therefore consider the following system of ordinary differential equations:
\begin{align}\label{Eqn ODEs}
    \frac{dy}{dx} = F(x,y,z), && \frac{dz}{dx} = G(x,y,z),
\end{align}
where $F$ and $G$ are arbitrary functions. Before we dive into the geometrical analysis of this system, let us comment on some of its features. First, the existence and uniqueness of solutions to this system is guaranteed by familiar theorems when $F$ and $G$ satisfy suitable properties \parencite[§2.2, Theorem 2.2]{Teschl2012}.
Second, note that, generically, we can expect the solutions to be precisely the one-dimensional curves that have $y$ and $z$ slopes described by (\ref{Eqn ODEs}). Hence, we should also expect the solutions to depend on two constants of integration $(y_0,z_0)$. This latter fact will prove  important later when we compute the Cartan characters of this system.

Let us now introduce the relevant geometrical apparatus. Notice that the above system can be faithfully represented on $\mathbb{R}^3$ using the following two one-forms:
\begin{align}\label{Eqn OneForms}
    \theta_1=dy-F(x,y,z)dx, && \theta_2 =dz-G(x,y,z)dx.
\end{align}
But what do we really mean when we say that the forms (\ref{Eqn OneForms}) ``faithfully'' represent the equations (\ref{Eqn ODEs})? The answer is intuitively clear, but we do not yet have the resources to state it precisely. Let us therefore set it aside for later (and take it up in proper detail in Appendix \ref{SSec Jets}).
Moreover, we will soon see how to generalize this representational procedure to cases of higher order and to cases where we are dealing with PDEs. For now, let us set these issues aside and define exterior differential systems:
\begin{definition}[Exterior differential system]
    An \textit{exterior differential system} is given by an ideal $\mathcal{I}\subseteq\Omega^{\bullet}(M)$ that is closed under exterior differentiation, i.e., $d\mathcal{I}\subseteq \mathcal{I}$. We call such $\mathcal{I}$ a \textit{differential ideal}.
\end{definition}

Recall that an ideal of a ring $R$ is a subgroup of $R$ under $R$-addition that is closed under the $R$-product with the entire ring (see, e.g., \cite[12]{Eisenbud1995}). We discuss why ideals are the appropriate kind of structure for exterior differential systems at the end of this subsection. In the literature, one typically assumes that the ideal $\mathcal{I}$ contains no functions. In other words, one assumes that the intersection $\mathcal{I}\cap\Omega^0(M)$ \edit{contains only the zero function}. This does not dramatically decrease the generality of the framework. For suppose that $\mathcal{I}\cap\Omega^0(M)$ \edit{is non-trivial and is generated by} a collection of smooth functions $\{f_1,\dots,f_n\}$, where $n$ is a natural number. It follows by the submersion level set theorem that the zero locus of these functions is a smooth manifold if $\{df_1,\dots, df_n\}$ are linearly independent at each point of $M$ (\cite[105]{Lee2012}). We may therefore write the exterior differential system on the zero locus of $\{f_1,\dots,f_n\}$ instead and thereby get rid of all the functions in $\mathcal{I}$.

Coming back to our example, we identify $M$ with $\mathbb{R}^3$ and we take $\theta_1$ and $\theta_2$ as the starting point for generating the entire $\mathcal{I}$. However, $\mathcal{I}$ does not consist \textit{only} of $\theta_1$ and $\theta_2$; it also consists of all the wedge products $\beta\wedge \theta_i$, where $\beta$ is an arbitrary form, for $i=1,2$. Moreover, it would seem that the closure condition demands that we also include in $\mathcal{I}$ the following two-forms:
\begin{align}
\begin{aligned}
\label{Eqn TwoForms}
    d\theta_1 &= \frac{\partial F}{\partial y}\,dx\wedge dy+\frac{\partial F}{\partial z}\,dx\wedge dz
           = \frac{\partial F}{\partial y}\,dx\wedge\theta_1+\frac{\partial F}{\partial z}\,dx\wedge\theta_2,\\
d\theta_2 &= \frac{\partial G}{\partial y}\,dx\wedge dy+\frac{\partial G}{\partial z}\,dx\wedge dz
           = \frac{\partial G}{\partial y}\,dx\wedge\theta_1+\frac{\partial G}{\partial z}\,dx\wedge\theta_2.
\end{aligned}
\end{align}
However, the calculation shows that $d\theta_1$ and $d\theta_2$ already lie in the ideal and need not be added by hand.

We now have a new geometrical understanding of systems of differential equations. But how should we make sense of their \textit{solutions} in this new setting? In the framework of EDS, solutions of systems of differential equations are represented by integral manifolds:
\begin{definition}[Integral manifold]
    An \textit{integral manifold} $N$ of a differential ideal $\mathcal{I}$ is given by an immersion $f:N\rightarrow M$ such that $f^*\mathcal{I}=0$.
\end{definition}
So what would be the integral manifolds in our example? Let us tackle this question dimension by dimension. Recall that zero-dimensional manifolds are precisely the countable sets equipped with the discrete topology. We will therefore first look at countable subsets of $\mathbb{R}^3$. Since $\mathcal{I}$ contains no functions, it follows that every countable subset of $\mathbb{R}^3$ is an integral manifold since first- and higher-order forms would vanish when pulled-back on such a countable subset.

What about one-dimensional integral manifolds? This is where the situation gets a bit more interesting. Of course, we cannot give an concrete description of these manifolds absent a concrete expression for $F$ and $G$ in the same sense in which it's not possible to write down a concrete expression for the solution of (\ref{Eqn ODEs}). Nevertheless, we can say at least \textit{something} about these integral manifolds. The kernels of $\theta_1$ and $\theta_2$ at each point of $p$ in $\mathbb{R}^3$ are two-dimensional subspaces of $T_p\mathbb{R}^3\cong \mathbb{R}^3$. Moreover, $\theta_1$ and $\theta_2$ are linearly independent at every point, whatever the functions $F$ and $G$ may be: $\theta_1$ contains $dy$ but not $dz$, and $\theta_2$ contains $dz$ but not $dy$. The two kernels are therefore distinct planes, and their intersection is a one-dimensional subspace of $T_p\mathbb{R}^3$, i.e.,\ a line attached to each point $p$ in
$\mathbb{R}^3$. Since we are assuming that everything is smooth, we know that the two kernels, as well as their intersections, vary smoothly as we vary $p$ in $\mathbb{R}^3$. This allows us to define a family of one-dimensional submanifolds of $\mathbb{R}^3$ by choosing a starting point $p$ and then smoothly connecting all the intersections as far as possible. Let us call one such submanifold $N_p$. Clearly, when we pull back $\theta_1$ and $\theta_2$ to $N_p$, they are going to be simply zero precisely because the one-dimensional tangent space of $N_p$ at each of its points is, by construction, the intersection of the two kernels. Hence, we have a reasonable candidate for an integral manifold! Of course, we must also verify that the two-forms (\ref{Eqn TwoForms}) are zero when pulled back to $N_p$ as well as the rest of the ideal. This follows pretty straightforwardly: since the forms in equation (\ref{Eqn TwoForms}) are \textit{two}-forms, their pull-back onto a one-dimensional submanifold necessarily has to vanish. Consequently, the entire ideal vanishes.

Finally, as it turns out, there are no two-dimensional integral manifolds because on such manifolds the one-forms $\theta_1$ and $\theta_2$ would also have to vanish. But we have already seen that their common kernel is just one-dimensional so there cannot be such a two-dimensional integral manifold.
We will return to the integral manifolds and our example in \S\ref{SSec Characters} when we discuss integral elements. Note that the definition of an integral manifold also reveals why we work with an ideal in the definition of an exterior differential system and not with some other structure. \edit{Suppose that $f^*\alpha=0$ for some $\alpha\in\mathcal{I}$. Then, for any $\beta\in\Omega^{\bullet}(M)$, we also have $f^*(\beta\wedge\alpha)=f^*\beta\wedge f^*\alpha=0$ and $f^*(d\alpha)=d(f^*\alpha)=0$. The forms that vanish on an integral manifold therefore automatically form a differential ideal, and nothing is lost or added by passing from a set of generators to the differential ideal that they generate.}

This discussion also allows us to respond to an earlier question. Namely, it gives us resources to state precisely what it means that an EDS represents ``faithfully'' a system of differential equations. An EDS \textit{faithfully represents} a system of differential equations just in case \textit{the vanishing of the pull-back of $\mathcal{I}$ onto the space of \edit{independent} variables is equivalent to the original differential equations}. Let us illustrate this briefly with our example. Consider an immersion $f:\mathbb{R}\rightarrow\mathbb{R}^3$ such that $x\mapsto(x,y(x),z(x))$. We see that $f^*\theta_1 = (y'-F)dx$ and $f^*\theta_2 = (z'-G)dx$. The vanishing of these pullbacks is equivalent to the original differential equations and EDS therefore represents the system faithfully. If \edit{this condition} is satisfied, the integral manifolds defined by $f$ will be precisely the graphs of solutions of the original system.

\subsection{Integral Elements, Polar Spaces, Flags, and Cartan Characters}\label{SSec Characters}
Having defined exterior differential systems and integral manifolds, we can now introduce further notions that culminate in the definition of Cartan characters. In a sense that we are going to make precise, Cartan's characters turn out to be directly related to Penrose's dynamical functional freedom. However, first, we must introduce integral elements, polar spaces, and integral flags.

Looking at our example, we notice that there exists a vector field $E=\partial_x+F\partial_y+G\partial_z$ on $\mathbb{R}^3$ such that $\theta_1(E)=\theta_2(E)=0$. Every form in $\mathcal{I}$ therefore vanishes on the line spanned by $E$ at each point. This motivates the following definition:
\begin{definition}[Integral element]
A linear subspace $E\subseteq T_xM$ is said to be an \emph{integral element} of $\mathcal{I}$ if $\varphi_E=0$ for all $\varphi\in\mathcal{I}$. Here $\varphi_E$ denotes the restriction of $\varphi$ to $E$, i.e.,\ the pull-back of $\varphi_x$ along the inclusion $E\hookrightarrow T_xM$. Explicitly, a $k$-form $\varphi$ satisfies $\varphi_E=0$ just in case $\varphi_x(v_1,\dots,v_k)=0$ for all $v_1,\dots,v_k\in E$; in particular, forms of degree higher than $\dim E$ impose no condition.
\end{definition}
Integral elements are clearly very closely related to integral manifolds. For instance, we see that at every point of an integral manifold, the tangent space constitutes an integral element.\footnote{The converse, however, fails in general: not every integral element is tangent to an integral manifold \parencite{McKay2019}. The reason is that being an integral element is an algebraic condition at a single point, whereas the tangent spaces of an integral manifold are integral elements that must fit together smoothly from point to point, and this imposes differential conditions that need not be visible in $\mathcal{I}$ at any single point.}

What can be said about the integral elements of our example EDS? In some sense, the answer to this question mirrors the one we gave for integral manifolds in \S\ref{SSec Ideal}. However, it also reveals important differences between the two notions. Once again, let us proceed dimension by dimension. For all points $p$ in $\mathbb{R}^3$, the zero-dimensional vector space $\{0\}\subseteq T_p\mathbb{R}^3$ is an integral element. Recall that the reason for this is that we are assuming that $\mathcal{I}$ does not contain any functions. Moving one dimension higher, we see that the vector field $E$ encodes information about one-dimensional integral elements. In particular, for all points $p$ in $\mathbb{R}^3$, the one-dimensional vector space $E_p\subseteq T_p\mathbb{R}^3$, defined by $E$, is an integral element. In fact, notice that $E$ is precisely the tangent vector field to the one-dimensional integral submanifolds described in \S\ref{SSec Ideal}. Finally, moving yet one dimension higher, we see that there are no two-dimensional integral elements: a two-dimensional subspace of $T_p\mathbb{R}^3$ on which both $\theta_1$ and $\theta_2$ vanish would have to be contained in $\ker\theta_1|_p\cap\ker\theta_2|_p$, which is only one-dimensional.

\begin{editblock}
Given an integral element $E$, we may ask whether it can be enlarged to an integral element of one dimension higher. The answer is governed by the \emph{polar space} of $E$.

\begin{definition}[Polar space, polar equations]
Let $E \subseteq T_xM$ be an integral element of $\mathcal{I}$ of dimension $p$, with basis $e_1, \dots, e_p$. The \emph{polar space} of $E$ is the vector space
\begin{equation}
  H(E) = \{\, v \in T_xM \mid \varphi(v, e_1, \dots, e_p) = 0 \text{ for all } \varphi \in \mathcal{I} \text{ of degree } p+1 \,\}.
\end{equation}
The linear functions $v \mapsto \varphi(v, e_1, \dots, e_p)$ on $T_xM$ that appear here are called the \emph{polar equations} of $E$. The number of linearly independent polar equations is the codimension of the polar space, $c(E) = \dim T_xM - \dim H(E)$.
\end{definition}

The polar space does not depend on the choice of basis, and it always contains $E$ itself. Its significance is the following: for a vector $v \notin E$, the enlarged subspace $E + \mathbb{R}v$ is an integral element if and only if $v \in H(E)$ (\cite[ch.~III]{Bryant1991}; \cite[\S1.3]{Bryant2014}). The polar equations are thus the linear conditions that a new direction must satisfy if $E$ is to be extended along it, and $E$ admits no extension at all precisely when $H(E) = E$. Note that for $E = \{0\}$ the polar equations are simply the one-forms of $\mathcal{I}$, evaluated at $x$.

Let us compute the polar spaces in our example. For $\{0\} \subseteq T_p\mathbb{R}^3$, the polar equations are $\theta_1$ and $\theta_2$, so that $c(\{0\}) = 2$ and $H(\{0\}) = \ker\theta_1 \cap \ker\theta_2 = E_p$, the line spanned by the vector field $E$ at $p$. This recovers the fact that there is exactly one integral line through each point. For $E_p$ itself, we need the two-forms in $\mathcal{I}$. These are combinations of forms $\alpha \wedge \theta_i$, with $\alpha$ an arbitrary one-form, and of multiples of $d\theta_i$. For the former, $(\alpha \wedge \theta_i)(v, E) = -\alpha(E)\,\theta_i(v)$, and for the latter equation (\ref{Eqn TwoForms}) gives
\begin{equation}
  \iota_E\, d\theta_1 = \frac{\partial F}{\partial y}\,\theta_1 + \frac{\partial F}{\partial z}\,\theta_2,
  \qquad
  \iota_E\, d\theta_2 = \frac{\partial G}{\partial y}\,\theta_1 + \frac{\partial G}{\partial z}\,\theta_2 .
\end{equation}
The polar equations of $E_p$ are therefore again spanned by $\theta_1$ and $\theta_2$. Hence $c(E_p) = 2$ and $H(E_p) = E_p$: the integral line $E_p$ admits no extension to a two-dimensional integral element, in agreement with what we found above.

Cartan's insight was that the generality of the solutions of an exterior differential system can be read off from the way in which the number of polar equations grows as an integral element is built up one dimension at a time.

\begin{definition}[Integral flag, characters]
Let $E \subseteq T_xM$ be an integral element of dimension $n$. An \emph{integral flag} of $E$ is a nested sequence of subspaces
\begin{equation}
  \{0\} = E_0 \subset E_1 \subset \dots \subset E_n = E, \qquad \dim E_k = k .
\end{equation}
Each $E_k$ is itself an integral element. Writing $c_k = c(E_k)$, the \emph{characters} of the flag are the non-negative integers
\begin{equation}
  s_0 = c_0, \qquad s_k = c_k - c_{k-1} \quad (0 < k < n), \qquad s_n = \dim M - n - c_{n-1} .
\end{equation}
\end{definition}

For $k < n$, the character $s_k$ is the number of \emph{new} linearly independent polar equations that appear when the flag is extended from $E_{k-1}$ to $E_k$. The last character $s_n$ is defined so that
\begin{equation}
  s_0 + s_1 + \dots + s_n = \dim M - n ; \label{eq:charsum}
\end{equation}
it is the dimension of the space of directions, beyond those of $E$ itself, in which $E_{n-1}$ can still be extended. (If $E$ admits no extension, then $s_n = c_n - c_{n-1}$ as well.) Two consequences are worth recording. First, the sequence of characters has exactly $n+1$ entries, where $n$ is the dimension of the integral manifolds one is looking for; in the applications of \S\ref{Sec Rigorously}, $n$ is the number of independent variables (see Appendix~\ref{SSec Jets}). Secondly, by \eqref{eq:charsum}, once $s_0, \dots, s_{n-1}$ have been computed the last character is fixed by a count of dimensions.

In general, the characters depend on the flag and not only on $E$: the number of independent polar equations can drop when the subspaces $E_k$ are specially situated. There is, however, a criterion that singles out the flags whose characters are meaningful. \emph{Cartan's bound} states that the $n$-dimensional integral elements of $\mathcal{I}$ close to $E$, at $x$ and at nearby points of $M$, form a family that depends on at most
\begin{equation}
  \dim M + s_1 + 2 s_2 + \dots + n s_n \label{eq:cartantest}
\end{equation}
parameters: $\dim M$ parameters for the point of $M$, and at most $s_1 + 2s_2 + \dots + n s_n$ for the integral elements at each point. If these integral elements form a smooth family that depends on exactly this number of parameters, then the flag is called \emph{regular} and $E$ is called \emph{ordinary}. This criterion is known as \emph{Cartan's test}. All regular flags of an ordinary integral element have the same characters, and these are locally constant as $E$ varies among ordinary integral elements. They are the \emph{Cartan characters} of the exterior differential system (\cite[ch.~III]{Bryant1991}; \cite[\S1.4]{Bryant2014}). In practice, Cartan's test is a matter of comparing two numbers: the dimension of the space of $n$-dimensional integral elements at a point, which can usually be found by elementary means, and the number $s_1 + 2s_2 + \dots + n s_n$ computed from a candidate flag.

The significance of the Cartan characters is given by the \emph{Cartan--K\"ahler theorem} (\cite[ch.~III]{Bryant1991}; \cite[chs.~5 and 8]{IveyLandsberg2016}). Suppose that the exterior differential system is real-analytic and that $E$ is an ordinary integral element. Then there exists an integral manifold tangent to $E$, and the $n$-dimensional integral manifolds near it are parametrised by
\begin{equation}
  s_0 \text{ constants},\quad s_1 \text{ functions of one variable},\quad \dots,\quad s_n \text{ functions of } n \text{ variables}.
\end{equation}
The proof constructs the integral manifold by solving a sequence of initial-value problems along a regular flag: starting from a point, one builds an integral curve, then an integral surface containing that curve, and so on, and at the $k$-th stage one is free to prescribe $s_k$ functions of $k$ variables. A regular flag thus plays the role of a nested sequence of initial submanifolds, none of which is characteristic, and Cartan's test is what replaces the informal requirement of \S\ref{Sec TestCases} that the initial-value surface be chosen `correctly'. Two limitations should be kept in mind. The theorem is local, in keeping with the local character of functional freedom noted in \S\ref{Sec FF Heuristically}. And it holds only for real-analytic data, i.e.,\ when the differential forms that generate $\mathcal{I}$ and the functions prescribed at each stage are given locally by convergent power series, since each step of the construction rests on the Cauchy--Kovalevskaya theorem; strictly speaking, the `arbitrary functions' that the characters count are arbitrary analytic functions.

In our example we have $n = 1$, the only integral flag at $p$ is $\{0\} \subset E_p$, and $c_0 = 2$. Hence $s_0 = 2$ and $s_1 = \dim M - 1 - c_0 = 0$. The flag passes Cartan's test: there is one integral line through each point, so the integral lines form a manifold of dimension $3 = \dim M + s_1$. The Cartan characters are therefore $(s_0, s_1) = (2, 0)$, and the Cartan--K\"ahler theorem tells us that the solutions depend on two constants and on no arbitrary functions. This confirms our initial observation that a solution of (\ref{Eqn ODEs}) is fixed by the two constants of integration $(y_0, z_0)$. At the other extreme, when $s_n > 0$ the solutions depend on arbitrary functions of \emph{all} $n$ variables. A system of this kind is underdetermined; we will meet examples in \S\ref{SSec Gauge} and \S\ref{SSec KFF}.

It remains to ask which of the Cartan characters are invariant, and under what. One should distinguish two questions here. The first question concerns a fixed exterior differential system $(M, \mathcal{I})$. As just noted, the sequence $(s_0, \dots, s_n)$ is the same for every regular flag, so that in this sense \emph{all} of the Cartan characters are invariants of $(M, \mathcal{I})$, and not only the last. The second question concerns the differential equations that the system represents. One and the same system of differential equations can be represented by different exterior differential systems, whose integral manifolds are in one-to-one correspondence but whose characters differ. Consider the simplest case: the empty system of equations on a single function $u(x)$ of one variable, whose `solutions' are all such functions. On $\mathbb{R}^2$ with coordinates $(x, u)$ and $\mathcal{I} = \{0\}$, every line is an integral element, there are no polar equations, and we find $(s_0, s_1) = (0, 1)$: one function of one variable, as expected. On $\mathbb{R}^3$ with coordinates $(x, u, p)$ and $\mathcal{I}$ generated by $du - p\,dx$, the integral curves on which $dx \neq 0$ are the curves $x \mapsto (x, u(x), u'(x))$, which correspond one-to-one to the functions $u$; now $(s_0, s_1) = (1, 1)$. Adding a further coordinate for the second derivative gives $(2, 1)$, and so on. The solutions are the same throughout, yet $s_0$ can be made to take any value we please.

The passage from one of these descriptions to the next is an instance of \emph{prolongation}, the operation of adjoining the derivatives of the unknowns as new variables (see Appendix~\ref{SSec Jets}). Under prolongation the characters of an exterior differential system change according to
\begin{equation}
  s_k \longmapsto s_k + s_{k+1} + \dots + s_n
\end{equation}
\parencite[\S4.2]{Bryant2014}. The lower characters therefore grow with each prolongation, whereas the last non-zero character $s_q$ and its index $q$ stay the same. More generally, what different descriptions of the same solutions have in common is the last non-zero character, at the same level $q$ \parencite[Remark~4]{Bryant2014}. The underlying reason is simple. A function of $q$ variables has room to absorb any finite number of functions of fewer variables---for example, its own values and derivatives along a hypersurface---so that the question of how many functions of fewer than $q$ variables a solution depends on has no answer that is independent of the description. The statement that the solutions depend on $s_q$ functions of $q$ variables, by contrast, does not depend on the description.

This is the sense in which only the last non-zero Cartan character is invariant, and it affords us the means of substantiating Penrose's remark, recalled in \S\ref{Sec FF Heuristically}, that only the leading term of the polynomial exponent is meaningful. If $(s_0, \dots, s_n)$ are the Cartan characters of an exterior differential system and $s_q$ is the last non-zero one, then the full sequence corresponds to Penrose's formal expression
\begin{equation}
  \infty^{\,s_0 + s_1 \infty + s_2 \infty^2 + \dots + s_q \infty^q},
\end{equation}
of which only the leading term, $\infty^{s_q \infty^q}$, is independent of the way in which the equations have been written down. This suggests that Cartan characters are the way to make functional freedom rigorous, and it is this thesis which we test in the next section.
\end{editblock}

\section{Functional Freedom Rigorously: Recovering Test Cases}\label{Sec Rigorously}
In this section, we defend the following thesis: \textit{functional freedom is encoded in the sequence of Cartan characters; in particular, the value of the last non-zero Cartan character is the lower exponent and its label is the upper exponent in Penrose's functional freedom counts.} \edit{More explicitly, we claim that if $(s_0,\dots,s_n)$ are the Cartan characters of the exterior differential system that represents a theory, and $s_q$ is the last non-zero such character, then the dynamical functional freedom of the theory is $\infty^{s_q\infty^q}$.} We support this thesis by reformulating the test cases of \S\ref{Sec TestCases} as exterior differential systems and computing their Cartan character tables. \edit{In each case we exhibit an integral flag of an $n$-dimensional integral element satisfying the independence condition (Appendix~\ref{SSec Jets}), where $n$ is the number of independent variables, and we check by means of Cartan's test that the flag is regular (\S\ref{SSec Characters}). Our calculations match the functional freedoms counted by Penrose for the wave equation, the heat equation, and vacuum Maxwell theory. For gauge theories (\S\ref{SSec Gauge}, \S\ref{SSec GR-Rig}), for quantum mechanics (\S\ref{SSec QM-Rig}), and for strings (\S\ref{SSec String-Rig}), the relation to Penrose's counts is less direct, and we discuss those relations on a case-by-case basis.}

\subsection{Wave Equation in $(3+1)$-Dimensions}\label{SSect Wave-Rig}
We can represent the wave equation of \S\ref{SSec Wave} on $\mathbb{R}^9$ coordinatized by the four space-time coordinates, one field value coordinate, and four coordinates corresponding to the first partial derivatives of the field value.\footnote{A similar exterior differential system to the one we analyse here can be found in \textcite{Estabrook2016}. More specifically, Estabrook analyses the system of three Klein--Gordon scalar fields in four spacetime dimensions and arrives at consistent results with both Penrose's results and our own.} Symbolically, we will refer to these as $(t,x,y,z,\varphi,\varphi_t,\varphi_x,\varphi_y,\varphi_z)$, respectively. The wave equation can then be represented by the differential ideal generated by the form
\begin{align}
\begin{aligned}
    \theta &= d\varphi-\varphi_t dt - \varphi_x dx-\varphi_y dy-\varphi_z dz,\ \text{with} \\
    d\theta &= dt\wedge d\varphi_t + dx\wedge d\varphi_x + dy\wedge d\varphi_y + dz\wedge d\varphi_z.
\end{aligned}
\end{align}
Here $\theta$ encodes the fact that $(\varphi_t, \varphi_x, \varphi_y, \varphi_z)$ are to be understood as first partial derivatives of $\varphi$ and $d\theta$ encodes the usual commutative property of first partial derivatives. Information about the wave equation itself is encoded in the ``dynamical" four-form
\begin{align} 
    \psi &= d\varphi_t\wedge dx\wedge dy\wedge dz + d\varphi_x\wedge dt\wedge dy\wedge dz - d\varphi_y\wedge dt\wedge dx\wedge dz + d\varphi_z\wedge dt\wedge dx\wedge dy.
\end{align}

Let us construct an integral flag for this exterior differential system. As always, we choose $E_0=\{0\}$ and inquire about the kernel of the one-form sector of the ideal. We see that the polar equations are simply given by $\theta$ and so the space of one-dimensional integral elements is parametrized by eight independent parameters. Since there is only one such polar equation, we see that the zeroth Cartan character is $s_0=1$. Moreover, we choose as our basis vector the vector field $E_1=\partial_t+\varphi_t\partial_{\varphi}$, which satisfies $\theta(E_1)=0$ and so it indeed lies in the space of one-dimensional integral elements.

To obtain the next Cartan character $s_1$, we must calculate all the contractions of $E_1$ with the two-form sector of the ideal and count the number of new, independent polar equations. The two-form sector of the ideal consists of $d\theta$ as well as of two-forms of the kind $\alpha\wedge\theta$, where $\alpha$ is an arbitrary one-form. Recall that we must include these latter forms since we are dealing with an ideal of $\Omega^{\bullet}(\mathbb{R}^9)$. The contractions are easy to calculate and yield the answers
\begin{align}
\begin{aligned}
    \iota_{E_1}d\theta &= d\varphi_t,\ \text{and} \\
    \iota_{E_1} (\alpha\wedge\theta) &= \alpha(E_1)\theta - \theta(E_1)\alpha = \alpha(E_1)\theta,
\end{aligned}
\end{align}
and so we see that there is only one new independent polar equation defined by $d\varphi_t$. This means that $s_1=1$ and that we may choose $E_2 = \partial_x +\varphi_x\partial_{\varphi}$ as our second basis vector.

To obtain the next Cartan character $s_2$, we must calculate all the contractions of $E_1$ \textit{and} $E_2$ with the three-form sector of the ideal and count the number of the new, independent polar equations. The three-form sector of the ideal consists of forms of the kind $\alpha\wedge d\theta$ and $\beta\wedge\theta$, where $\alpha$ is an arbitrary one-form and $\beta$ is an arbitrary two-form. The contractions are, again, not too difficult to compute and yield the results
\begin{align}
\begin{aligned}
    \iota_{E_2}\iota_{E_1}(\alpha\wedge d\theta) &= \alpha(E_1)d\varphi_x + \alpha(E_2)d\varphi_t,\ \text{and} \\
    \iota_{E_2}\iota_{E_1} (\beta\wedge\theta) &= \beta(E_1,E_2)\theta.
\end{aligned}
\end{align}
Once again, we see that there is only one new and independent polar equation, namely the one defined by \edit{$d\varphi_x$}. This means that $s_2 = 1$ and that we may choose $E_3 = \partial_y + \varphi_y\partial_{\varphi}$ as our third basis vector.

To obtain the final non-zero Cartan character $s_3$, we must calculate all the contractions of $E_1$, $E_2$, and $E_3$ with the four-form sector of the ideal. The four-form sector consists of $\psi$ and forms of the kind $\beta\wedge d\theta$ and $\gamma\wedge\theta$, where $\beta$ and $\gamma$ are arbitrary two- and three-forms, respectively. The contractions are a little bit more lengthy to compute in this case but yield the results
\begin{align}
\begin{aligned}
    \iota_{E_3}\iota_{E_2}\iota_{E_1}\psi &= -d\varphi_z, \\
    \iota_{E_3}\iota_{E_2}\iota_{E_1}(\beta\wedge d\theta) &= \beta(E_1,E_2)d\varphi_y - \beta(E_1,E_3)d\varphi_x + \beta(E_2,E_3)d\varphi_t,\ \text{and} \\
    \iota_{E_3}\iota_{E_2}\iota_{E_1}(\gamma\wedge\theta) &= \gamma(E_1,E_2,E_3)\theta.
\end{aligned}
\end{align}
Now, we see that there are two new and independent polar equations: one defined by $d\varphi_y$ and one defined by $d\varphi_z$. This means that the Cartan character is $s_3=2$. \edit{There are no further polar equations to compute: the integral elements that satisfy the independence condition are four-dimensional, so the sequence of characters ends with $s_4$, and by \eqref{eq:charsum} we have $s_4=\dim M-4-(s_0+s_1+s_2+s_3)=9-4-5=0$. Hence $s_3$ is the final non-zero character. The flag is regular: at each point of $\mathbb{R}^9$, the four-dimensional integral elements satisfying the independence condition are parametrised by the second derivatives of $\varphi$, i.e., by symmetric $4\times4$ matrices subject to the one linear condition imposed by the wave equation. They form a family of dimension $9=s_1+2s_2+3s_3+4s_4$, as Cartan's test requires.} 

In summary, we have that $(s_0,s_1,s_2,s_3)=(1,1,1,2)$ are the only non-zero Cartan characters. Notice that this results confirms our hypothesis. The label of the final non-zero Cartan character is $3$ and its value is $2$; this corresponds to functional freedom of $\infty^{s_3\infty^3} = \infty^{2\infty^3}$ in agreement with the results given by Penrose's heuristic procedure. Information about the entire integral flag, which we have just computed, is summarized in table \ref{tab:wave}.

\edit{We can now also say what goes wrong with the light cone of \S\ref{SSec Wave}. A null hyperplane is characteristic for the wave equation, and a flag whose three-dimensional member $E_3$ projects onto a null hyperplane of spacetime is not regular. For such a flag one finds the characters $(1,1,1,1,1)$: the dynamical form $\psi$ contributes no new polar equation at the third step, and the shortfall reappears in $s_4$ by the dimension count \eqref{eq:charsum}. The entry $s_3=1$ is precisely the `incorrect' count $\infty^{1\infty^3}$. But these characters fail Cartan's test, since $s_1+2s_2+3s_3+4s_4=10\neq9$, and so they carry no information about the generality of the solutions.}

\begin{table}[htbp]
\centering
\begin{tabular}{@{} l l l @{}}
\toprule
Flag & Polar equations & Cartan characters \\
\midrule
$E_0 = \{0\}$
  & $\langle \theta \rangle$
  & $s_0 = 1$ \\
$E_1 = \langle \partial_t+\varphi_t\partial_{\varphi} \rangle$
  & $\langle \theta,\ d\varphi_t \rangle$
  & $s_1 = 1$ \\
$E_2 = \langle\partial_t+\varphi_t\partial_{\varphi},\ \partial_x+\varphi_x\partial_{\varphi}\rangle$
  & $\langle \theta,\ d\varphi_t,\ d\varphi_x\rangle$
  & $s_2=1$ \\
$E_3 = \langle\partial_t+\varphi_t\partial_{\varphi},\ \partial_x+\varphi_x\partial_{\varphi},\ \partial_y+\varphi_y\partial_{\varphi}\rangle$
  & $\langle \theta,\ d\varphi_t,\ d\varphi_x,\ d\varphi_y,\ d\varphi_z \rangle$
  & $s_3 = 2$ \\
$E_4$
  & $\langle \theta,\ d\varphi_t,\ d\varphi_x,\ d\varphi_y,\ d\varphi_z \rangle$
  & $s_4 = 0$ \\
\bottomrule
\end{tabular}
\caption{Integral flag, polar equations, and Cartan characters for the wave equation in $(3+1)$-dimensions.}
\label{tab:wave}
\end{table}

\subsection{Heat Equation in $(1+1)$-Dimensions}\label{SSec Heat-Rig}
We can represent the heat equation of \S\ref{SSec Heat} on $\mathbb{R}^5$ coordinatized by two space-time coordinates, one field value coordinate, and two coordinates corresponding to the first partial derivatives of the field value. Symbolically, we will refer to these as $(t,x,\varphi,\varphi_t,\varphi_x)$, respectively. The heat equation can then be represented by the differential ideal generated by the form
\begin{align}
\begin{aligned}
    \theta &= d\varphi - \varphi_t dt - \varphi_x dx,\ \text{with} \\
    d\theta &= dt\wedge d\varphi_t + dx\wedge d\varphi_x.
\end{aligned}
\end{align}
Both $\theta$ and $d\theta$ have exactly the same interpretation as before encoding the information that $(\varphi_t,\varphi_x)$ are first partial derivatives and that the second partial derivatives commute. Information about the heat equation itself is encoded in the dynamical two-form
\begin{align}
\begin{aligned}
    \psi &= \varphi_t dt\wedge dx + d\varphi_x \wedge dt,\ \text{with} \\
    d\psi &= d\varphi_t\wedge dt\wedge dx.
\end{aligned}
\end{align}

Let us construct the integral flag for this exterior differential system. The polar equations for the one-form sector are simply given by $\theta$ and so the zeroth Cartan character is simply $s_0=1$. Moreover, we choose $E_1 = \partial_t+\varphi_t\partial_{\varphi}$ as our basis, which clearly satisfies $\theta(E_1)=0$.

To obtain the next Cartan character $s_1$, we calculate the contractions of $E_1$ with the two-form sector of the ideal and count the number of independent polar equations. The two-form sector consists of $\psi$, $d\theta$ as well as forms of the kind $\alpha\wedge\theta$, where $\alpha$ is an arbitrary one-form. The contractions are, respectively,
\begin{align}
\begin{aligned}
    \iota_{E_1}\psi &= \varphi_tdx - d\varphi_x, \\
    \iota_{E_1} d\theta &= d\varphi_t,\ \text{and} \\
    \iota_{E_1}(\alpha\wedge\theta) &= \alpha(E_1)\theta.
\end{aligned}
\end{align}
We therefore have two new polar equations: one defined by $d\varphi_t$ and one defined by $\varphi_t dx-d\varphi_x$. This means that the Cartan character is $s_1=2$ and that we may choose $E_2 = \partial_x +\varphi_x\partial_{\varphi}+\varphi_t\partial_{\varphi_x}$ as our new basis vector. We will see that $s_1$ is, in fact, the last non-zero Cartan character.

It is a nice exercise to do this (somewhat lengthy) computation for $s_2$ explicitly. However, since there are no new polar equations at this level, we simply report the results of the contractions. With 
\begin{align}
\begin{aligned}
    \iota_{E_2}\iota_{E_1} d\psi &= d\varphi_t, \\
    \iota_{E_2}\iota_{E_1} (\alpha\wedge\psi) &= \alpha(E_2)(\varphi_t dx - d\varphi_x), \\
    \iota_{E_2}\iota_{E_1} (\alpha\wedge d\theta) &= \alpha(E_1)(d\varphi_x -\varphi_t dx) + \alpha(E_2)d\varphi_t,\ \text{and} \\
    \iota_{E_2}\iota_{E_1} (\beta\wedge\theta) &= \beta(E_1,E_2)\theta,
\end{aligned}
\end{align}
we see that there are indeed no new polar equations at this level and so $s_2 = 0$. \edit{Indeed, this was bound to happen: by \eqref{eq:charsum}, $s_2=\dim M-2-(s_0+s_1)=5-2-3=0$, and since the integral elements satisfying the independence condition are two-dimensional, there are no characters beyond $s_2$. The flag is regular: the two-dimensional integral elements at a point are parametrised by the second derivatives $(\varphi_{tt},\varphi_{tx},\varphi_{xx})$ subject to $\varphi_{xx}=\varphi_t$, a family of dimension $2=s_1+2s_2$.}

In summary, we have that $(s_0,s_1) = (1,2)$ are the only non-zero Cartan characters. Again, this confirms our hypothesis since it suggests that functional freedom of the heat equation in $(1+1)$-dimensions is $\infty^{2\infty^1}$, in agreement with Penrose's results given in \S\edit{\ref{SSec Heat}}. Information about the entire integral flag, which we have just computed, is summarized table \ref{tab:heat}.

\begin{table}[htbp]
\centering
\begin{tabular}{@{} l l l @{}}
\toprule
Flag & Polar equations & Cartan characters \\
\midrule
$E_0 = \{0\}$
  & $\langle \theta \rangle$
  & $s_0 = 1$ \\
$E_1 = \langle \partial_t+\varphi_t\partial_{\varphi} \rangle$
  & $\langle \theta,\ d\varphi_t,\ \varphi_t\,dx - d\varphi_x \rangle$
  & $s_1 = 2$ \\
$E_2 = \langle\partial_t+\varphi_t\partial_{\varphi},\ \partial_x+\varphi_x\partial_{\varphi}+\varphi_t\partial_{\varphi_x}\rangle$
  & $\langle \theta,\ d\varphi_t,\ \varphi_t\,dx - d\varphi_x \rangle$
  & $s_2=0$ \\
\bottomrule
\end{tabular}
\caption{Integral flag, polar equations, and Cartan characters for the heat equation in $(1+1)$-dimensions.}
\label{tab:heat}
\end{table}

\begin{editblock}
The framework also resolves the puzzle of \S\ref{SSec Heat}. The flag above begins with the direction of $\partial_t$, so that $E_1$ projects onto a line $x=\text{const}$, which is non-characteristic. Suppose that we begin instead with a line tangent to $t=\text{const}$, spanned by $e=\partial_x+\varphi_x\partial_{\varphi}+a\,\partial_{\varphi_x}+b\,\partial_{\varphi_t}$. Then $\iota_e\psi=(a-\varphi_t)\,dt$, so that $E_1$ extends to a two-dimensional integral element satisfying the independence condition only if $a=\varphi_t$. In that case $\psi$ contributes no polar equation, and the polar equations of $E_1$ are spanned by $\theta$ and $d\varphi_x-\varphi_t\,dx-b\,dt$. The characters of this flag are therefore $(s_0,s_1,s_2)=(1,1,1)$, and its $s_1=1$ is exactly the `incorrect' count $\infty^{1\infty^1}$ of \S\ref{SSec Heat}. However, this flag is not regular: it predicts a family of integral elements of dimension $s_1+2s_2=3$ at each point, whereas the actual dimension is $2$. Cartan's test is thus what tells apart the pathological initial-value surfaces from the non-pathological ones: the former are the characteristic ones, and the flags adapted to them fail the test.
\end{editblock}

\subsection{Vacuum Maxwell Equations in $(3+1)$-Dimensions}\label{SSec MaxwellRig}
We can assemble the electric and magnetic fields into the Faraday tensor $F$ and its Hodge dual $\star F$, both of which are two-forms on spacetime. Their components are given by the following matrices, respectively:
\begin{align}
F_{\mu\nu} =
    \begin{pmatrix}
        0 & -E_x & -E_y & -E_z \\
        E_x & 0 & B_z & -B_y \\
        E_y & -B_z & 0 & B_x \\
        E_z & B_y & -B_x & 0
    \end{pmatrix},
\qquad
(\star F)_{\mu\nu} =
    \begin{pmatrix}
        0 & B_x & B_y & B_z \\
        -B_x & 0 & E_z & -E_y \\
        -B_y & -E_z & 0 & E_x \\
        -B_z & E_y & -E_x & 0
    \end{pmatrix}.
\end{align}
We then write $F=\frac{1}{2}F_{\mu\nu}dx^{\mu}\wedge dx^{\nu}$ and $\star F=\frac{1}{2}(\star F)_{\mu\nu}dx^{\mu}\wedge dx^{\nu}$. The vacuum Maxwell equations then take a particularly simple form when expressed using the Faraday tensor:
\begin{align}
    dF=0, && \text{and} && d\star F=0.
\end{align}
Alternatively, we can work with the four-potential $A$. The four-potential is a one-form with coefficients $A_{\mu}=(-\phi,A_x,A_y,A_z)$, where $\phi$ and $\mathbf{A}=(A_x,A_y,A_z)$ are the familiar scalar and vector potentials related to the fields by $F_{\mu\nu}=\partial_{\mu}A_{\nu} - \partial_{\nu}A_{\mu}$.

In the following, we present two different exterior differential systems for vacuum Maxwell theory: one on a space coordinatized in terms of $F$ alone, and one on a space coordinatized by both $F$ and $A$.\footnote{The EDS for vacuum Maxwell theory has been studied, e.g., in \textcite[Appendix D]{Hermann1978} and the Cartan character table for the gauge-free version is reported in \textcite{Estabrook2008}.} We will see that the Cartan character tables of these two systems differ in an important sense. While in the first case we recover Penrose's result $s_3=4$, in the second case we recover the result $s_4=1$ that can be interpreted as encoding the one \textit{gauge degree of freedom}. In \textcite{Kratky_Read2024}, we worried that functional freedom might be committed to the reductive interpretation of gauge theory---a seemingly undesirable result. The two calculations presented below demonstrate that functional freedom is compatible with other interpretations of gauge theory.

\subsubsection{...without Gauge Freedom}\label{SSec NoGauge}
The vacuum Maxwell theory \textit{without gauge freedom}, as presented in \S\ref{SSec Maxwell} and just above, can be represented on $\mathbb{R}^{10}$ coordinatized by four space-time coordinates and six field coordinates. Symbolically, we will refer to these as $(x^{\mu},F_{\mu\nu})$, where we let the Greek indices range over $t,x,y,z$ and no summation is implied. The Maxwell equations are then captured by the differential ideal generated by the closed three-forms
\begin{align}
\begin{aligned}
    \theta_1 &= dF = \frac{1}{2}dF_{\mu\nu}\wedge dx^{\mu}\wedge dx^{\nu},\ \text{and} \\
    \theta_2 &= d\star F = \frac{1}{2}d(\star F)_{\mu\nu}\wedge dx^{\mu}\wedge dx^{\nu}.
\end{aligned}
\end{align}

Let us now construct the integral flag. Since there are no one-forms and two-forms in this ideal, we may begin the integral flag arbitrarily, e.g., by choosing $E_1=\partial_t$ and $E_2=\partial_x$. This also means that $s_0=s_1=0$. The three-form sector of the ideal consists of both $\theta_1$ and $\theta_2$ and we obtain the contractions
\begin{align}
\begin{aligned}
    \iota_{E_2}\iota_{E_1}\theta_1 &= dF_{tx} = -dE_x,\ \text{and} \\
    \iota_{E_2}\iota_{E_1}\theta_2 &= d(\star F)_{tx} = dB_x.
\end{aligned}
\end{align}
We therefore have two new polar equations at this level and $s_2=2$. Moreover, nothing prevents us from choosing $\partial_y$ as the third basis vector $E_3$.

The four-form sector consists of form of the kind $\alpha\wedge\theta_1$ and $\alpha\wedge\theta_2$, where $\alpha$ is an arbitrary one-form. The relevant contractions are
\begin{align}
\begin{aligned}
    \iota_{E_3}\iota_{E_2}\iota_{E_1}(\alpha\wedge\theta_1) &= \alpha(E_1)dF_{xy} - \alpha(E_2)dF_{ty} + \alpha(E_3)dF_{tx} \\
    &= \alpha(E_1)dB_z + \alpha(E_2)dE_y - \alpha(E_3)dE_x,\ \text{and} \\ 
    \iota_{E_3}\iota_{E_2}\iota_{E_1}(\alpha\wedge\theta_2) &= \alpha(E_1)d(\star F)_{xy} - \alpha(E_2)d(\star F)_{ty} + \alpha(E_3)d(\star F)_{tx} \\  
    &= \alpha(E_1)dE_z - \alpha(E_2)dB_y + \alpha(E_3)dB_x.
\end{aligned}
\end{align}
So we see that we have four new polar equations that are defined by $dB_z, dE_y, dE_z$, and $dB_y$, respectively. Therefore, $s_3=4$. \edit{Finally, $s_4=\dim M-4-(s_2+s_3)=10-4-6=0$ by \eqref{eq:charsum}. The flag is regular: at each point, the four-dimensional integral elements satisfying the independence condition are parametrised by the $24$ first derivatives of the six field components subject to the $8$ Maxwell equations, a family of dimension $16=2s_2+3s_3$.}

In summary, we have that $(s_2, s_3)=(2,4)$ are the only non-zero Cartan characters. Once again, this confirms our hypothesis since it suggests that the functional freedom of vacuum Maxwell theory is $\infty^{4\infty^3}$, in agreement with Penrose. Information about the entire flag, which we have just computed, is summarized in table \ref{tab:maxwell-no-gauge}.

\begin{table}[htbp]
\centering
\begin{tabular}{@{} l l l @{}}
\toprule
Flag & Polar equations & Cartan characters \\
\midrule
$E_0 = \{0\}$
  & $\{0\}$
  & $s_0 = 0$ \\
$E_1 = \langle \partial_t \rangle$
  & $\{0\}$
  & $s_1 = 0$ \\
$E_2 = \langle \partial_t,\ \partial_x \rangle$
  & $\langle dE_x,\ dB_x \rangle$
  & $s_2 = 2$ \\
$E_3 = \langle \partial_t,\ \partial_x,\ \partial_y \rangle$
  & $\langle dE_x,\ dB_x,\ dB_z,\ dE_y,\ dE_z,\ dB_y \rangle$
  & $s_3 = 4$ \\
$E_4 = \langle \partial_t,\ \partial_x,\ \partial_y,\ \partial_z \rangle$
  & $\langle dE_x,\ dB_x,\ dB_z,\ dE_y,\ dE_z,\ dB_y \rangle$
  & $s_4 = 0$ \\
\bottomrule
\end{tabular}
\caption{Integral flag, polar equations, and Cartan characters for the vacuum Maxwell equations without gauge freedom in $(3+1)$-dimensions.}
\label{tab:maxwell-no-gauge}
\end{table}

\subsubsection{...with Gauge Freedom}\label{SSec Gauge}
The vacuum Maxwell theory \textit{with gauge freedom} can be represented on $\mathbb{R}^{14}$ coordinatized by four space-time coordinates and ten field coordinates. Symbolically, we will refer to these as $(x^{\mu},A_{\mu},F_{\mu\nu})$, where the Greek \edit{indices range over} $t,x,y,z$ and no summation is implied. The Maxwell equations are then captured by the differential ideal generated by
\begin{align}
\begin{aligned}
    \theta &= dA-F = dA_{\mu}\wedge dx^{\mu} - \frac{1}{2}F_{\mu\nu}\ dx^{\mu}\wedge dx^{\nu},\ \text{with} \\
    d\theta &= -dF = - \frac{1}{2}dF_{\mu\nu}\wedge dx^{\mu}\wedge dx^{\nu},\ \text{and} \\
    \psi &= -d\star F = \edit{-}\frac{1}{2}d(\star F)_{\mu\nu}\wedge dx^{\mu}\wedge dx^{\nu}.
\end{aligned}
\end{align}

Let us now construct the integral flag. We choose $E_1$ arbitrarily as $E_1 = \partial_t$ since there are no one-forms in the ideal and this means that $s_0=0$.  Contracting with the two-form sector of the ideal we obtain the contraction
\begin{align}
    \iota_{E_1}\theta = d\phi+E_xdx+E_ydy+E_zdz.
\end{align}
This is a new polar equation and so $s_1 =1$. We choose the second integral element as $E_2 = \partial_x-E_x\partial_{\phi}$.

The three-form sector is \edit{generated} by $d\theta$, $\psi$, and forms of the kind $\alpha\wedge \theta$, where $\alpha$ is an arbitrary one-form. The relevant contractions are
\begin{align}
\begin{aligned}
    \iota_{E_2}\iota_{E_1}\psi &= -d(\star F)_{tx} = -dB_x, \\
    \iota_{E_2}\iota_{E_1}d\theta &= -dF_{tx} = dE_x,\ \text{and} \\
    \iota_{E_2}\iota_{E_1}\edit{(\alpha\wedge\theta)} &= -\alpha(E_1) (dA_x+B_zdy-B_ydz) + \text{old},
\end{aligned}
\end{align}
where `old' denotes terms that are linear combinations of forms already known from previous steps. In total, these are three new polar equations and so we have $s_2 = 3$. Furthermore, we choose $E_3=\partial_y-E_y\partial_{\phi}-B_z\partial_{A_x}$ and proceed to the next step.

The four-form sector of the ideal is generated by forms of the kind $\alpha\wedge\psi$, $\alpha\wedge d\theta$, and $\beta\wedge\theta$, where $\alpha$ is an arbitrary one-form and $\beta$ an arbitrary two-form. We note down only the following new contractions:
\begin{align}
\begin{aligned}
    \iota_{E_3}\iota_{E_1}\psi &= -d(\star F)_{ty} = -dB_y, \\ 
    \iota_{E_3}\iota_{E_2}\psi &= -d(\star F)_{xy} = dE_z, \\ 
    \iota_{E_3}\iota_{E_1}d\theta &= -dF_{ty} = dE_y, \\
    \iota_{E_3}\iota_{E_2}d\theta &= -dF_{xy} = -dB_z,\ \text{and} \\
    \iota_{E_3} \theta &= -dA_y-B_x dz.
\end{aligned}
\end{align}
These, in turn, give rise to five new polar equations so $s_3 = 5$. Next, we choose $E_4 = \partial_z-E_z\partial_{\phi}+B_y\partial_{A_x}-B_x{\partial_{A_y}}$ and proceed to the final step.

The five-form sector grows large and it would get unwieldy to report all the contractions. Moreover, most of them don't yield any new polar equations. The only contraction that gives rise to something new is
\begin{equation}
    \iota_{E_4}\theta = -dA_z.
\end{equation}
Hence, the final non-zero Cartan character is $s_4=1$. \edit{(This agrees with the dimension count \eqref{eq:charsum}: $s_4=\dim M-4-(s_1+s_2+s_3)=14-4-9=1$.)} This encodes the fact there is one degree of freedom associated with the gauge freedom corresponding to the choice of one scalar field when fixing the electromagnetic gauge.

In summary, we have that $(s_0,s_1,s_2,s_3,s_4) = (0,1,3,5,1)$. \edit{The flag is regular: at each point, the integral elements are parametrised by the $16$ first derivatives of $A_{\mu}$, of which the antisymmetric part is fixed by $F$, together with the $16$ admissible first derivatives of $F$, a family of dimension $10+16=26=s_1+2s_2+3s_3+4s_4$.} This suggests that the functional freedom of this theory is $\infty^{\infty^4}$. \edit{A non-zero last character means that the system is underdetermined (\S\ref{SSec Characters}): its solutions depend on arbitrary functions of all four spacetime variables, here the gauge function $\lambda$ in $A\mapsto A+d\lambda$. Note also that $s_3=5$, and not $4$. The additional function of three variables is a residual gauge freedom: once the gauge function of four variables has been used up along the last direction of the flag, there remains the freedom of gauge transformations that are constant in that direction. In this example the gauge-reduced count is thus recovered as $s_3-s_4=4$, although, since the lower characters are not invariant, this relation should be regarded as a heuristic and not as a general rule.} However, vacuum Maxwell theory \textit{with} gauge freedom is empirically equivalent to the vacuum Maxwell theory \textit{without} gauge freedom. It is therefore curious (and problematic for Penrose) that we get diverging results for their functional freedoms.\footnote{\label{fn-wolfread}One could take the fact that models of the two formulations of electromagnetism have different functional freedoms to have to do with the fact that models of the respective formulations have different representational capacities when it comes to modelling boundary phenomena---see \textcite{Wolf2023-WOLRBT-2}. This is an interesting line of thought, but we will not pursue it further in this article.} We return to this point in \S\ref{Sec Arguments}.

\begin{table}[htbp]
\centering
\begin{tabular}{@{} l l l @{}}
\toprule
Flag & Polar equations & Cartan characters \\
\midrule
$E_0 = \{0\}$
  & $\{0\}$
  & $s_0 = 0$ \\
$E_1 = \langle v_t \rangle$
  & $\langle \sigma_{\phi} \rangle$
  & $s_1 = 1$ \\
$E_2 = \langle v_t, v_x \rangle$
  & $\langle \sigma_{\phi}, dE_x, dB_x, \sigma_x \rangle$
  & $s_2 = 3$ \\
$E_3 = \langle v_t, v_x, v_y \rangle$
  & $\langle \sigma_{\phi}, dE_x, dB_x, \sigma_x, dE_y, dE_z, dB_y, dB_z, \sigma_y \rangle$
  & $s_3 = 5$ \\
$E_4 = \langle v_t, v_x, v_y, v_z \rangle$
  & $\langle \sigma_{\phi}, dE_x, dB_x, \sigma_x, dE_y, dE_z, dB_y, dB_z, \sigma_y, \sigma_z \rangle$
  & $s_4 = 1$ \\
\bottomrule
\end{tabular}
\caption[Integral flag for the vacuum Maxwell equations with gauge freedom]{Integral flag, polar equations, and Cartan characters for the vacuum Maxwell equations with gauge freedom in $(3+1)$-dimensions. The basis vectors of the flag are
$v_t = \partial_t$,
$v_x = \partial_x - E_x\partial_{\phi}$,
$v_y = \partial_y - E_y\partial_{\phi} - B_z\partial_{A_x}$, and
$v_z = \partial_z - E_z\partial_{\phi} + B_y\partial_{A_x} - B_x\partial_{A_y}$.
The one-forms arising from contractions with $\theta$ are
$\sigma_{\phi} = d\phi + E_x\,dx + E_y\,dy + E_z\,dz$,
$\sigma_x = dA_x + B_z\,dy - B_y\,dz$,
$\sigma_y = dA_y + B_x\,dz$, and
$\sigma_z = dA_z$.}
\label{tab:maxwell-gauge}
\end{table}

\subsection{Vacuum General Relativity in $(n+1)$-Dimensions}\label{SSec GR-Rig}
The examples discussed so far demonstrate that the complexity of the calculation of Cartan characters grows quite rapidly as we move on to more complicated theories. For this reason, various numerical methods were developed and used for the computation of Cartan characters of theories of physical interest.\footnote{See \textcite{Wahlquist1993} who demonstrates his Monte Carlo algorithm on the exterior differential systems for various geometries introduced in \textcite{Estabrook-Wahlquist:1989}. In the more recent papers, Estabrook refers to a Wolfram Mathematica package that he used for the numerical computations (\cite{Aksteiner2013}).} As for our present case, vacuum general relativity, we are not going to reproduce the full computation of the Cartan character table here and will merely cite some of the relevant results from the literature. One notable result is due to \textcite{Estabrook2005}, who  computes numerically the Cartan character table for the tetrad equations of vacuum general relativity without any gauge restrictions and reports the following result: $(s_0,s_1,s_2,s_3,s_4) = (0,4,12,14,10)$. \edit{Here, as in \S\ref{SSec Gauge}, the last character is non-zero because the system is underdetermined: $s_4=10$ corresponds to the ten arbitrary functions of four variables in the gauge freedom of the tetrad formulation (four for diffeomorphisms and six for local Lorentz rotations of the tetrad). Taken at face value, our thesis therefore assigns to this formulation the functional freedom $\infty^{10\infty^4}$, which is a measure of its gauge freedom and not of its physical degrees of freedom. The gauge-reduced count is hidden in the next character: by the heuristic of \S\ref{SSec Gauge}, $s_3=14$ comprises ten residual gauge functions of three variables together with $s_3-s_4=4$ physical ones, in agreement with Penrose's $\infty^{4\infty^3}$. We stress that this last step is a heuristic and not a theorem. A rigorous confirmation would require computing the Cartan characters of a gauge-reduced exterior differential system for vacuum general relativity, in the manner of \S\ref{SSec NoGauge}.}

However, this does not demonstrate the general results cited in \S\ref{Sec TestCases}. Moreover, we are not aware of a fully general calculation in the literature that would give the the Cartan character table for vacuum general relativity in an arbitrary dimension. This does not undermine our hypothesis that functional freedom is best conceptualised using exterior differential systems, but rather merely highlights the difficulty of performing such calculations for more complicated theories.

\subsection{Non-Relativistic Quantum Mechanics of $n$ Particles in $d$ Dimensions}\label{SSec QM-Rig}
Quantum mechanics of $n$ particles in $d$-dimensional space is governed by the Schrödinger equation given by (\ref{Eqn Schrodinger}). However, the precise mathematical form of this equation depends on the choice of the Hilbert space to which $\psi$ belongs and the precise form of $H$. Since we understand $\psi$ as the wavefunction of $n$ particles in $d$ dimensions, we take $\psi$ to be a complex-valued, square-integrable function of $nd$ variables. Moreover, for simplicity, we are going to work with the \textit{free} Hamiltonian suitable for particles that do not interact with each other and are not subject to any external forces. This also seems to be the context that Penrose has in mind.

In non-relativistic quantum mechanics, the free Hamiltonian for a single particle $H_0$ is simply proportional to the Laplacian operator:
\begin{equation}
    H_0=\frac{-\hbar^2}{2m}\nabla^2.
\end{equation}
Here $m$ is the mass of the particle and $\nabla^2$ is the Laplacian. The free Hamiltonian for $n$ particles is then simply a sum of $n$ free single-particle Hamiltonians. \textit{Prima facie}, this would seem to reduce the problem to that of the heat equation discussed in \S\ref{SSec Heat} and \S\ref{SSec Heat-Rig}. However, this is not quite right since $\psi$ is a complex-valued function and has to be decomposed as $\psi=\phi+i\chi$, where $\phi$ and $\chi$ are real-valued functions, in order for the equation to be formalisable as an EDS.

The Schrödinger equation then decomposes into its real \edit{and} imaginary parts as follows:
\begin{align}
    \hbar\frac{\partial\phi}{\partial t} = H\chi, && \hbar\frac{\partial\chi}{\partial t} = -H\phi.
\end{align}
Let us note one interesting feature of this system that will simplify our argument below. Let us assume, for simplicity, that the particles are all of identical mass. Then we can see that, as far as the mathematical structure of the equation is concerned, it does not matter whether the second-derivative terms in the Laplacian on the right-hand side of the Schrödinger equation correspond to distinct position coordinates of a single particle or a single position coordinates of distinct particles. Of course, physically speaking, these are very different situations. However, mathematically speaking, only the \textit{total number} of second-derivative terms on the right hand side matters. We will exploit this feature to treat the cases of general $n$ and $d$ at once. Putting everything together, and working in units such that the constant prefactor is equal to one, we obtain the following system of equations:
\begin{align}\label{Eqn QM-final}
    \frac{\partial\phi}{\partial t} = -\left(\sum_{i=1}^{D} \frac{\partial^2}{\partial x_i^2} \right)\chi, &&
    \frac{\partial\chi}{\partial t} = +\left(\sum_{i=1}^{D} \frac{\partial^2}{\partial x_i^2} \right)\phi.
\end{align}
where $x_i$ are the spatial dimensions and $D=nd$ is the total number of (not fully interpreted) second-derivative terms.

This system can now be easily formalised as an EDS. We represent it on $\mathbb{R}^{3D+5}$ \edit{coordinatized} by $D+1$ space-time coordinates, $2$ field coordinates, and $2D+2$ field-derivative coordinates. Symbolically, we write these coordinates as $(t,x_1,\dots,x_D,\phi,\chi,\phi_t,\chi_t,\phi_{x_1},\chi_{x_1},\dots,\phi_{x_D},\chi_{x_D})$. Equations (\ref{Eqn QM-final}) are then captured by the differential ideal generated by the two  forms
\begin{align}
\begin{aligned}
    \theta_1 = d\phi - \phi_t dt - \sum_{i=1}^{D}\phi_{x_i}dx_i, &&
    \theta_2 = d\chi - \chi_t dt - \sum_{i=1}^D\chi_{x_i}dx_i,\ \text{with} \\
    d\theta_1 = dt\wedge d\phi_t + \sum_{i=1}^{D}dx_i\wedge d\phi_{x_i}, &&
    d\theta_2 = dt\wedge d\chi_t + \sum_{i=1}^D dx_i\wedge d\chi_{x_i},
\end{aligned}
\end{align}
and the following two dynamical $(D+1)$-forms:
\begin{align}
\begin{aligned}
    \omega_1 &= d\phi\wedge \bigwedge_{i=1}^D dx_i \edit{+} \sum_{i=1}^D (-1)^i\ d\chi_{x_i}\wedge dt\wedge dx_1 \wedge\dots\wedge \widehat{dx_i}\wedge \dots\wedge dx_D, \\
    \omega_2 &= d\chi\wedge \bigwedge_{i=1}^D dx_i \edit{-} \sum_{i=1}^D(-1)^i\ d\phi_{x_i}\wedge dt\wedge dx_1 \wedge\dots\wedge \widehat{dx_i}\wedge \dots\wedge dx_D.
\end{aligned}
\end{align}
Here the hat over $dx_i$ stands for the omission of this term from the wedge product.

We need not explicitly calculate all the steps of our usual iterative procedure to see what the character table must be. Nevertheless, we sketch what it would look like. At the first step, we have two new polar equations given by the forms $\theta_1$ and $\theta_2$ and so $s_0=2$. We also see that these two forms cannot really generate any new polar equations at higher steps of the iteration. The exterior derivatives $d\theta_1$ and $d\theta_2$ then generate two new polar equations at each step and so $s_1=\dots=s_{D-1}=2$. \edit{Finally, at the last step, the contractions of $\omega_1$ and $\omega_2$ yield two further polar equations in addition to the two coming from $d\theta_1$ and $d\theta_2$, and so $s_D=4$. By \eqref{eq:charsum}, $s_{D+1}=(3D+5)-(D+1)-(2D+4)=0$. In summary, we have $(s_0,s_1,\dots,s_{D-1},s_D,s_{D+1}) = (2,2,\dots,2,4,0)$ for the Cartan characters of this system. The flag is regular: the integral elements at a point are parametrised by the second derivatives of $\phi$ and $\chi$ subject to the two equations (\ref{Eqn QM-final}), a family of dimension $(D+1)(D+2)-2=D^2+3D$, which equals $s_1+2s_2+\dots+Ds_D=D(D-1)+4D$. The functional freedom of this theory is therefore $\infty^{4\infty^D}=\infty^{4\infty^{nd}}$.}

\begin{editblock}
This does \emph{not} coincide with Penrose's count $\infty^{2\infty^{nd}}$ (\S\ref{SSec QM}). The upper exponent agrees; what differs is the lower exponent, which is twice that offered by Penrose. The reason for this discrepancy is the one that we have already encountered for the heat equation (\S\ref{SSec Heat}, \S\ref{SSec Heat-Rig}). Penrose's count is a count of the data on a slice of constant time: the real and imaginary parts of $\psi$. But the slices of constant time are characteristic for the Schr\"odinger equation, just as they were for the heat equation. The regular flag used above ends instead in a hyperplane $x_D=\text{const}$, on which one is free to prescribe $\phi$, $\chi$, and their derivatives with respect to $x_D$: four functions of $D$ variables. Penrose's quantum-mechanical count is thus the analogue of the count $\infty^{1\infty^1}$ for the heat equation, which he himself rejects as incorrect.

Two remarks are in order. First, the comparative claims that Penrose bases on this count survive. That the functional freedom of the $n$-particle wavefunction is ``stupendously larger'' than that of $n$ single-particle wavefunctions depends only on the upper exponent, on which the two counts agree; and the estimate $\infty^{P\infty^n}$ for a single particle, in which the integer $P$ is left unspecified, is recovered with $P=4$. Secondly, the discrepancy is itself illuminating. The Cartan characters count the local, analytic solutions of the field equations. The physicist's count, by contrast, is a count of the admissible initial states, i.e.,\ of square-integrable functions on a slice of constant time, and the restriction to such states is a global condition of just the kind to which functional freedom is insensitive (\S\ref{Sec FF Heuristically}). For hyperbolic equations the two counts agree; for equations such as the heat equation and the Schr\"odinger equation, whose natural initial-value surfaces are characteristic, they come apart. We return to this point in \S\ref{SSSec FF-of-Quantum}.
\end{editblock}

\subsection{String Theory and AdS-CFT Estimates}\label{SSec String-Rig}
The estimates of functional freedom of various string theories and instances of the AdS-CFT correspondence are perhaps the most important cases, given the role they play in Penrose's arguments. Yet, it turns out that precisely in these crucial cases, functional freedom might not be well-defined. First, the task of calculating the Cartan character table for ``string theory'' or ``AdS-CFT correspondence'' is ambiguous given the wealth of distinct physical presentations of these two physical ``meta'' theories. Hence, to bring some order into this, we disambiguate according to criteria that we take to be most relevant for counting functional freedom.

In \S\ref{SSSec WS} and \S\ref{SSSec Target}, we treat bosonic string theory as a classical field theory on the worldsheet and the target space, respectively. We calculate its Cartan character table and explain how the reasoning extends to superstring theories. \edit{We recover Penrose's own counts once the constraints of the gauge-fixed theory are taken into account.} In \S\ref{SSSec QuantumST}, we treat the bosonic string as a quantum theory and attempt to define its functional freedom. Finally, in \S\ref{SSSec AdS/CFT}, we do this for the AdS-CFT correspondence.

\subsubsection{String Theories \textit{qua} Classical Worldsheet Theories}\label{SSSec WS}
We will work with the gauge-fixed Polyakov action
\begin{equation}
    S_P[X] = -\frac{1}{2\pi}\int_{\Sigma}d\tau d\sigma\ \eta^{\alpha\beta}\partial_{\alpha}X^{\mu}\partial_{\beta}X_{\mu},
\end{equation}
where $\Sigma$ is the string worldsheet coordinatized by $\tau$ and $\sigma$, $X^{\mu}$ are the embeddings of the string into the target space, and $\eta_{\alpha\beta}=\text{diag}(-1,1)$ is the gauge-fixed worldsheet metric. Indices $\alpha$ and $\beta$ are worldsheet indices ranging over $\tau$ and $\sigma$ and $\mu$ is a target space index ranging from $1$ to $D$, the target space dimension. From \S\ref{SSec MaxwellRig}, we already know that gauge fixing changes the resultant character table and so by working with the gauge-fixed Polyakov action, we are excluding the gauge degrees of freedom from the count. This is a loss of generality in our exposition, but we also take it to be quite uncontroversial that freedom generated by the two worldsheet reparametrizations and Weyl symmetry \textit{is}, in fact, unphysical. Hence, we do the right thing when we remove it. We come back to the issue of counting functional freedom of gauge theories in \S\ref{SSSec FF-of-Gauge}.

The Euler-Lagrange equations for this action yield a collection of $D$ wave equations on the worldsheet:
\begin{equation}
    (\partial_{\tau}^2-\partial_{\sigma}^2) X^{\mu} = 0.
\end{equation}
But the EDS for the wave equation has already been constructed in \S\ref{SSect Wave-Rig}. We can therefore proceed by analogy. We represent the system on $\mathbb{R}^{3D+2}$ coordinatized by $(\tau,\sigma,X^{\mu},X^{\mu}_{\tau},X^{\mu}_{\sigma})$. The ideal is then generated by the $D$  forms
\begin{align}
\begin{aligned}
    \theta^{\mu} &= dX^{\mu} - X^{\mu}_{\tau}d\tau - X^{\mu}_{\sigma}d\sigma,\ \text{with} \\
        d\theta^{\mu} &= d\tau\wedge dX^{\mu}_{\tau} + d\sigma\wedge dX^{\mu}_{\sigma},
\end{aligned}
\end{align}
and by the $D$ dynamical forms
\begin{align}
    \psi^{\mu} = dX^{\mu}_{\tau}\wedge d\sigma + dX^{\mu}_{\sigma}\wedge d\tau.
\end{align}
We therefore immediately see that $s_0=D$ and that we can choose $E_1 = \partial_{\tau}+X^{\mu}_{\tau}\partial_{X^{\mu}}$, where the sum over $\mu$ is implied, as the integral element. Contracting $E_1$ with $d\theta^{\mu}$ and $\psi^{\mu}$, we obtain
\begin{align}
\begin{aligned}
    \iota_{E_1}d\theta^{\mu} &= dX^{\mu}_{\tau},\ \text{and} \\
    \iota_{E_1}\psi^{\mu} &= -dX^{\mu}_{\sigma}.
\end{aligned}
\end{align}
Altogether this is $2D$ new polar equations and so we have $s_1=2D$.

In summary, we obtain the Cartan character table $(s_0,s_1)=(D,2D)$ which corresponds to functional freedom $\infty^{2D\infty^1}$\edit{, of the form $\infty^{a\infty^1}$ given by Penrose. (The flag is regular: the integral elements at a point are parametrised by the $3D$ second derivatives of the $X^{\mu}$ subject to the $D$ wave equations, a family of dimension $2D=s_1+2s_2$, where $s_2=0$ by \eqref{eq:charsum}.)} In particular, for the critical dimension $D=26$, we obtain $\infty^{52\infty^1}$. \edit{This is larger than Penrose's $\infty^{24\infty^1}$ for a single chiral sector, i.e., $\infty^{48\infty^1}$ in total. The reason is that the gauge-fixed equations of motion are not the whole of the gauge-fixed theory: the equation of motion of the worldsheet metric survives gauge fixing in the form of the Virasoro constraints, and conformal gauge leaves a residual freedom of conformal reparametrizations. Together these remove two of the $D$ fields, as is manifest in light-cone gauge, where only the $D-2$ transverse fields remain as independent solutions of the wave equation \parencite[ch.~2]{Green-Schwartz-Witten:1987}. The corresponding count is $\infty^{2(D-2)\infty^1}=\infty^{48\infty^1}$, in agreement with Penrose.} Generalization to the superstring case is not entirely straightforward because we are presently unaware of any treatment of exterior differential systems on supermanifolds. This is noteworthy especially given the fact that superstring theories are one of the main targets of Penrose's functional freedom critiques.

\subsubsection{String Theories \textit{qua} Classical Target Space Theories}\label{SSSec Target}
In parallel to the worldsheet formulation, string theory also tells a story about the physics of the target space into which the worldsheet of the string is embedded. However, the details of this story are subject to some philosophical debate (see \cite[chs. 9 and 10]{Huggett-Wuthrich:2025}). Setting these details aside, we take the picture of target space physics painted by (super)string theory to be, roughly, the following. Each excitation in the string Fock space corresponds to a different kind of physical field of increasing mass and spin. In a coherent state, these excitations may be understood as classical field configurations obeying classical field equations on the target space.

Regardless of the details, we see that this picture is difficult to formalize as an EDS. Most importantly, we have an infinite number of fields which forces the introduction of an infinite-dimensional jet space to support the relevant differential ideal. We are not aware of any extension of the theory of exterior differential systems to infinite jet spaces (see also our discussion in \S\ref{Sec Revisiting}). Moreover, issues about the generalization of the EDS framework to supergeometric context, which we raised already above are, of course, also applicable also in the target space context. This is because supermanifolds can be introduced also at the level of the target space.

\subsubsection{String Theories \textit{qua} Quantum Theories}\label{SSSec QuantumST}
Finally---and most importantly---we must treat the case of \textit{quantum} string theory since only the quantized theory of the string tells the full physical story.
For simplicity, let us consider the bosonic string again. The Fock space of bosonic string theory is generated from the states $|0,p_{\mu}\rangle$, where $p_{\mu}$ is the center-of-mass momentum of the string (\cite[76--79]{Green-Schwartz-Witten:1987}). The higher excitations are obtained by acting on these states with creation operators identified with the positive-number modes $\alpha^{\mu}_m$ and $\tilde{\alpha}^{\nu}_m$.\footnote{Furthermore, the physical states are only those states that are annihilated by a special operator constructed from the Virasoro operators.}  A generic state of the string therefore needs only \textit{one} wave-function over three momentum-space variables. This would, heuristically, correspond to the functional freedom of $\infty^{2\infty^3}$. Penrose doesn't talk about the functional freedom of quantum string theory so we cannot match this number with any of his predictions. Yet, it seems to be the most important functional freedom count since the quantum string theory is most physically significant.


\subsubsection{AdS-CFT Correspondence}\label{SSSec AdS/CFT}
Finally, a brief remark about the AdS-CFT correspondence. Since the AdS-CFT correspondence is an alleged equivalence between \textit{quantum field theories}, and since we currently do not have a good understanding of the DFF of quantum field theories (\S\ref{SSSec FF-of-Quantum}), it seems that the functional freedom of the two sides of the correspondence is ill-defined. Penrose's estimates then presumably relate the classical versions of these theories, in the sense that they count the DFF of the classical field theories corresponding to the two quantum field theories. We \edit{don't see} the merit of this since it's the quantum counterparts that matter for the equivalence. Hence, we leave the classical estimates aside.

\subsection{A Note on Kinematical Functional Freedom}\label{SSec KFF}
The above discussion gives us a satisfactory account of dynamical functional freedom. But can we make sense of \textit{kinematical} functional freedom in the EDS framework? \edit{It turns out that we can, and in the most obvious way: by taking the differential ideal to contain nothing but $0$.} This choice of ideal corresponds to the absence of dynamical equations, which is appropriate for KFF considerations.\footnote{For recent philosophical discussion on the kinematics/dynamics distinction, see \textcite{CurielKin, MarchForthcoming-MARCEA-15}.}

\begin{editblock}
Following our discussion in \S\ref{Sec FF Heuristically}, let us suppose that we have a spacetime $X$ of dimension $d$ and fields with $c$ components in total, so that the KFF of the theory is $\infty^{c\infty^d}$. A field configuration is a section of a fibre bundle $M$ over $X$, of dimension $d+c$. We take $\mathcal{I}=\{0\}$ on $M$, with the independence condition given by the volume form of $X$. Every submanifold of $M$ is then an integral manifold, and the $d$-dimensional integral manifolds that satisfy the independence condition are, locally, the graphs of field configurations. Every subspace of $T_xM$ is an integral element and there are no polar equations at all, so that $c_k=0$ for all $k$ and $s_0=\dots=s_{d-1}=0$. The last character, however, does not vanish: by \eqref{eq:charsum}, $s_d=\dim M-d=c$. (One might be tempted to conclude from the absence of polar equations that \emph{all} the characters vanish. But the last character counts the directions, beyond those of $E$ itself, in which $E_{d-1}$ can be extended, and here there are $c$ of them.) Every flag is regular: the $d$-planes that satisfy the independence condition at a point form a family of dimension $cd=d\,s_d$. The Cartan characters are therefore $(0,\dots,0,c)$, and the corresponding functional freedom is $\infty^{c\infty^d}$. This is precisely the KFF delivered by the heuristic count of \S\ref{Sec FF Heuristically}. (We have met the simplest instance already, in \S\ref{SSec Characters}: a single function of one variable, with characters $(0,1)$.)

KFF and DFF are thus not two conceptually distinct notions: KFF is the DFF of the empty system of field equations. Imposing field equations introduces polar equations, which shift the weight of the sequence from the last character to the earlier ones. For a deterministic theory $s_d$ drops to zero, and the upper exponent of the functional freedom drops below $d$; gauge theories in their unreduced formulations (\S\ref{SSec Gauge}, \S\ref{SSec GR-Rig}) are intermediate cases, in which $s_d$ equals the number of gauge functions. One point of contrast does remain. The calculation of KFF presupposes a division of the variables into dependent and independent ones, which enters through the dimension $d$ of the integral elements and through the independence condition. The physics examples discussed above certainly assume such a distinction, at least implicitly, and the EDS framework allows for its explicit implementation via the independence condition. However, a generic EDS need not contain any such information.\footnote{Consider, e.g., the Lagrangian submanifolds of Euclidean space (\cite[47--48]{McKay2019}). This is a legitimate EDS but none of the coordinates on Euclidean space are privileged as (in)dependent.} Of course, the pressing question is whether all the examples of \textit{physical relevance} presuppose such a distinction, but we set that question aside.
\end{editblock}


\section{Discussion}\label{Sec Arguments}
Having identified and elaborated a rigorous conceptual foundation for dynamical and kinematical functional freedom, we can now revisit our previous paper to see whether and how its conclusions are affected by this development. In \textcite{Kratky_Read2024}, we highlighted three conceptual issues pertaining to Penrose's heuristic prescription for obtaining DFF:
\begin{itemize}
    \item[(a)] an ambiguity in counting the DFF of gauge theories and the inflexible commitment of the counting procedure to a reductive interpretation of gauge theory,
    \item[(b)] the undesirable dependence of the counting procedure on a Hamiltonian formulation of the theory under consideration, and
    \item[(c)] uncertainty about how to count the DFF of quantum theories.
\end{itemize}
In our previous work, we offered tentative solutions to some of these problems. Regarding (a), we suggested that one's DFF count should depend on one's preferred interpretation of the gauge theory in question. This, however, did not square with the counting procedure we proposed since this procedure counted only the degrees of freedom of the gauge-reduced theory. Regarding (c), we speculated that the DFF of a quantum theory could be identified with the DFF of the classical theory whose quantization yields the quantum theory in question. However, we then promptly offered some arguments against this supposition.

We are now in a position to resolve some of these issues, and we do so in \S\ref{Sec Grudges}. In particular, we show that (a) and (b) can be answered satisfactorily with the help of the rigorous framework of EDS. Regarding (c), we show that functional freedom of quantum theories is still problematically ill-defined. In \S\ref{Sec Revisiting}, we revisit Penrose's arguments against string theory.

\subsection{Dissolving Grudges}\label{Sec Grudges}
Let us now tackle each of the above-mentioned issues in turn. Throughout this subsection, we try to distinguish between two ways of approaching them. On the one hand, we ask the exegetical and historical question of what Penrose himself thinks about these issues. We provide answers and support our claims by citing some personal communication on the topic from November 2023.  On the other hand, we ask the normative question of how these issues \textit{should} be dealt with given what we have learned about the conceptual structure of functional freedom in this paper.

\subsubsection{Functional Freedom of Gauge Theories}\label{SSSec FF-of-Gauge}
It's by now widely appreciated that the use of the term ``gauge theory'' in physics is ambiguous. We will use the term here somewhat loosely to mean any physical theory with (apparently) superfluous degrees of freedom, and we take electromagnetism as well as non-Abelian Yang--Mills theories as prime examples (for more details, see \textcite{Dougherty:2025}). The puzzle that such theories raise for the counting of DFF is simple to state: should the superfluous degrees of freedom be counted or not?

In \textcite{Kratky_Read2024}, we suggested that this should be a matter of interpretation. Somebody whose preferred interpretation of electromagnetism is \textit{literal}---in the sense of ascribing physical significance to the electromagnetic potential---would and should produce a different DFF count from somebody whose preferred interpretation of electromagnetism is \textit{gauge-invariant} or \textit{reductive}---in the sense of ascribing physical significance only to the electric and magnetic fields (for this terminology, see \cite{Belot:1998}). Furthermore, we pointed out that the counting procedure explained in \S\ref{Sec FF Heuristically} is implicitly committed to the reductive way of counting DFF. This was a seemingly undesirable result given the intuition just stated.

In personal correspondence regarding a draft of our previous paper on the topic \parencite{Kratky_Read2024}, Roger Penrose shared with us explicitly his views on counting the functional freedom of gauge theories:
\begin{quote}
    You are, of course, correct to point out that different descriptions of the same theory (such as Maxwell's) may involve different FF. But the ``gauge" freedom which provides this difference shouldn't really be counted in the resulting theory if we are concerned only with the observable consequence of the theory. Of course, in some theory more complicated than Maxwell's, such as various kinds of string theory, etc., it may not be so obvious which parameters are to be considered as merely ``gauge", so we may have to be a bit careful in working out what the resulting FF of a theory might actually be.\footnote{An excerpt from an e-mail to James Read from  6\textsuperscript{th} November 2023, 22:59.}
\end{quote}
We recognize three principal points in this passage: (i) gauge theories may involve different FF counts depending on formulation, but (ii) only the gauge-reduced count has observable consequences. Finally, (iii) it might not always be obvious which DOFs are gauge. Penrose's endorsement of (ii) squares nicely with the DFF counts found in his books. We have seen that Penrose repeatedly cites the DFF of electromagnetism as $\infty^{4\infty^3}$, which is the correct count only on the reductive interpretation of electromagnetism. Admittedly, the reductive interpretation is precisely the interpretation that works only with degrees of freedom with ``observable consequences''. For Penrose, our issue (a) is thus clearly a feature of FF rather than a genuine problem with the concept.

Regardless of Penrose's views, the formalisation of DFF in terms of EDS dissolves (a) also in our eyes. As we have seen in \S\ref{SSec MaxwellRig}, a gauge theory such as vacuum electromagnetism can be formalised using two distinct differential ideals: one which accords with the reductive interpretation of gauge theory (\S\ref{SSec NoGauge}) and one which accords with the literal interpretation (\S\ref{SSec Gauge}). \textit{The notion of functional freedom is thus committed to neither interpretation}. We believe that this is good news and we continue to maintain that DFF count should be sensitive to interpretation. This observation also underlines the major point of our previous paper: \textit{a discrepancy in DFF count need not automatically entail a discrepancy in the \edit{observable} consequences of the two theories.} The two EDS for electromagnetism have clearly the same observable consequences and yet they exhibit different functional freedoms.\footnote{Cf.\ footnote \ref{fn-wolfread}.} \edit{The difference is, moreover, of an intelligible kind: the functional freedom $\infty^{1\infty^4}$ of the formulation with potentials is a measure of its gauge freedom, i.e., of the underdetermination of the potentials by the field equations (\S\ref{SSec Gauge}).}


\subsubsection{Dependence on the Hamiltonian Formulation}
We have seen that the heuristic counting procedure introduced in \S\ref{Sec FF Heuristically} depends on there being a (constrained) Hamiltonian formulation of the theory in question. This is highly undesirable since many interesting classical theories, including a sector of GR, do not admit of this formulation. However, our findings in this paper reveal that constrained Hamiltonian systems were a red herring. Nothing in the framework of EDS depends on there being a Hamiltonian formulation of the theory in question. The DFF can thus be obtained completely independently of the constrained Hamiltonian counting procedure. We believe this is good news since it means that the notion of functional freedom is much more general than we previously envisaged. Issue (b) is therefore resolved.

\subsubsection{Functional Freedom of Quantum Theories}\label{SSSec FF-of-Quantum}
In \textcite{Kratky_Read2024}, we complained that despite the successes of the heuristic counting mechanism, it remains unclear how to count the DFF of quantum theories. Our suggestion was to identify the DFF of the quantum theory with the DFF of the classical theory whose quantization yields this quantum theory. However, this suggestion is subject to two objections: (i) not all quantum theories result from a quantization procedure, and (ii) some quantum theories have two distinct classical limits suggesting that DFF might be different depending on which classical limit we choose as our starting point. In any case, we now see that this is not what Penrose had in mind after all.

Even if we follow Penrose's suggestion, reviewed in \S\ref{SSec QM}, it remains unclear whether DFF of quantum theories is always well-defined. \edit{For one thing, we saw in \S\ref{SSec QM-Rig} that even for non-relativistic quantum mechanics Penrose's count and the count delivered by the Cartan characters differ in the lower exponent, because the slices of constant time on which quantum states are specified are characteristic for the Schr\"odinger equation. For another, there are quantum theories for which no finite count is available at all.} To see \edit{the latter}, consider the free quantum field theory of a single scalar field $\varphi$ in four-dimensions. In this theory, the field $\varphi$ is basically subject to equation (\ref{Eqn Wave}) with an additional $m^2\varphi$ mass term on the right-hand side. It is well known that this theory admits of a Fock representation whose basis states are labelled by particle numbers and three-momenta (see, e.g., \cite[20--21]{Schwartz:2014}). These three-momenta are taken relative to a chosen  frame of reference. The generic state is therefore a superposition of these basis states and can be described as an infinite sequence $(\psi_1(k_1),\psi_2(k_1,k_2), \dots)$ of momentum-space wavefunctions, one for each total particle number. If we follow Penrose's counting procedure, the DFF is, therefore, an infinity raised to the power of an infinite polynomial of unbounded order. \edit{In the terms of this article: the state is described by infinitely many functions of ever more variables, so that there could be no finite sequence of Cartan characters even if the Fock-space description could be cast as an exterior differential system (which, involving infinitely many unknown functions on spaces of unbounded dimension, it cannot).} This DFF count is clearly bigger than anything  we have encountered so far and it is certainly much bigger than the DFF count of the associated classical field theory. Moreover, it's clear that in this case \textit{there will be no final non-zero Cartan character}. Consequently, it remains open whether the DFF of this theory, and of quantum theories more generally, is actually well-defined.\footnote{There are various avenues which one might explore in taking up this question. For example, one might look to locally covariant formulations of quantum field theories (on which see \textcite{Fewster_2015}), which have some affinities with the geometrical framing of DFF via EDS which we have expounded in this article. Full exploration of such matters will have to wait for another day.}

\subsection{Revisiting Penrose's Arguments}\label{Sec Revisiting}
So far, we've rendered rigorous Penrose's conception of the functional freedom of a physical theory via exterior differential systems, thereby making good on some of his passing suggestions in this direction, and ameliorating concerns raised in \textcite[§2]{Kratky_Read2024} that this notion is not well-defined. At this point, however, one has to recall that our original discussion of functional freedom was situated in the context of Penrose's critiques of string theory. As such, it's only natural to ask whether the responses of \textcite{Kratky_Read2024} to those critiques continue to hold up, in light of the developments in this article.

First, there are arguments against string theory based upon counting functional freedom: these separate into what \textcite[§4.1]{Kratky_Read2024} call (i) a `classical physics argument', (ii) a `heterotic string argument', and (iii) an `AdS-CFT argument'. Let's take them in turn.

\emph{Ad} (i): the idea here is that `ordinary physics' requires a far larger amount of functional freedom than seems to be present in string theory (understood from a worldsheet point of view); moreover, \textcite[pp.\ 62--63]{Penrose2016} worries that the amount of functional freedom of worldsheet string theory might not be easily ascertainable. On the latter point: it strikes us as still correct to say---as we did in \textcite[pp.\ 17--18]{Kratky_Read2024}---that this is an epistemological issue and as such not directly problematic for string theory. And on the former point: this is certainly bolstered if we have to hand a more rigorous means of substantiating what it means for a theory to have a certain amount of functional freedom. But in any case, our point that the expectation that new physics should reproduce the functional freedom of `ordinary physics' seems specious continues to apply \parencite[p.\ 18]{Kratky_Read2024}.

\emph{Ad} (ii): the point here is that it is not obvious to \textcite[pp.\ 63--65]{Penrose2016} how to count the functional freedom of heterotic string theory, given that \emph{prima facie} the left- and right-moving modes seem to `live' in different numbers of spacetime dimensions. Our response to this concern \parencite[pp.\ 18--19]{Kratky_Read2024} was that  those working with the heterotic string take the critical dimension to be $D=10$, thereby ameliorating any ambiguity---in which case, this concern is discharged even before we get to rigorously delineating what the functional freedom of the heterotic string should be.

\emph{Ad} (iii): Here the worry concerns \emph{prima facie} mismatches between amounts of functional freedom on the two sides of the AdS-CFT correspondence \parencite[p.\ 921]{Penrose2004}. As in case (i), it certainly helps that the resources of this article might in principle allow one to be more rigorous \edit{about} these degrees of functional freedom (notwithstanding that our discussion in this article has been mostly classical, whereas the AdS-CFT correspondence is a duality between quantum theories); that being said, our rejoinder that we ``fail to see how FF considerations should bear on the issue of theory equivalence'' \parencite[p.\ 20]{Kratky_Read2024} continues to hold in any case.

The next argument which \textcite{Penrose2004, Penrose2016} adduces against string theory has to do with `exciting extra degrees of freedom'. The idea here, in brief, is that the extra degrees of freedom would have ``devastating effects on the macroscopic dynamics'' \parencite[p.\ 74]{Penrose2016}; we refer the reader to \textcite[§4.2]{Kratky_Read2024} for the full details, but in any case this reasoning is physically spurious quite apart from the definition of functional freedom; as such, the results of the present article do not help Penrose's case. Similarly, \textcite{Penrose2004, Penrose2016} argues that these extra degrees of freedom would be classically unstable, again calling into question the empirical adequacy of string theory---but again, this argument seems to rely on questionable physical reasoning (this time regarding the scope of the applicability of classical singularity theorems) quite apart from the definition of functional freedom.

The final argument against string theory presented by \textcite[p.\ 907]{Penrose2004} is what we called `the problem of initial data' \parencite[§4.4]{Kratky_Read2024}. The problem here is essentially that, since target space equations of motion in string theory require infinite orders in derivatives, there are open questions regarding the existence of well-posed Cauchy problems. \textcite[§4.4]{Kratky_Read2024} treat this as a legitimate open problem, and the resources of the present article would seem to bolster it, in the sense that we can now secure a more rigorous understanding of the amount of functional freedom which would be required in order to fix all the relevant parameters. But there are also interesting technical issues here: if one is dealing with field equations of \emph{infinite} order, then one will have to deal with infinite jets---which go beyond any of the technical material presented earlier in the present article. So, while the work we have developed here on the one hand seems to bolster this argument, on the other hand it reveals that there is yet more mathematical work to be done.

Stepping back, then, what we see is that while there is a certain set of arguments against string theory presented by \textcite{Penrose2004, Penrose2016} which does indeed seem to be bolstered by a more rigorous understanding of functional freedom, it's not clear in any case that those arguments are on solid ground. Moreover, in the case of the problem of initial data, we've seen that there is yet more technical work to be done (specifically: the theory of Cartan characters for differential systems of infinite order). There are also arguments against string theory regarding its purported empirical adequacy which are not assisted in any substantial way by a more rigorous understanding of functional freedom. As such, overall, we maintain that the counterarguments which we presented in \textcite{Kratky_Read2024} on behalf of string theory  continue to hold water.


\section{Conclusion}\label{Sec Conclusion}
In this article, we've succeeded in setting functional freedom on a rigorous footing \edit{by identifying it with the last non-zero Cartan character of an exterior differential system. From this formalism we have recovered Penrose's counts for classical field theories: directly for the wave equation, the heat equation, and gauge-reduced electromagnetism, and, with some further interpretation of the characters, for general relativity and the bosonic string. The formalism also explains why Penrose's heuristic procedure fails on characteristic initial-value surfaces, and it recovers kinematical functional freedom as a special case. The one count that we do not recover is that for non-relativistic quantum mechanics, where our lower exponent is twice Penrose's (\S\ref{SSec QM-Rig}).} Moreover, the formalism allowed us to dissolve various issues pertaining to the concept of functional freedom that remained unanswered since our previous work on the topic. Regardless of this increase in understanding, though, we believe that none of the arguments against string theory voiced by Penrose ultimately go through. However, at least they may now be formulated against the backdrop of rigorous mathematical theory.

That said, there are still some formal and philosophical questions about functional freedom that remain open. In particular, we still do not know how to define the functional freedom of quantum field theories (\S\ref{SSSec FF-of-Quantum}). We do not know how to generalize the theory of exterior differential systems to supermanifolds so that functional freedom of superstring theories can be rigorously computed (\S\ref{SSSec WS}). Finally, we do not know how to define \edit{functional} freedom of systems with an \edit{infinite} number of field variables such as those that arise in string theoretic contexts (\S\ref{SSSec Target}). Apart from formal issues, another philosophical project of interest could consist in finding ways to answer our chief philosophical complaint about the lack of clear physical and observational significance of functional freedom. In particular, the project could consists in finding ways to render functional freedom physically, observationally, or operationally significant such that it can do the work that Penrose wants it to do in his arguments. These are all exciting questions but we must leave their treatment to future work.

\section*{Acknowledgements}

We are very grateful to Baptiste Le Bihan and Christian Wüthrich for inviting us to contribute this volume, and to Roger Penrose for extended correspondence on functional freedom. Claude was used for bibliographical research, learning some aspects of the mathematics, formatting of the tables, and to verify the calculations in \S\ref{Sec Rigorously}. We bear the sole responsibility for the content.

\begin{appendix}

\section{Jet Bundles and Exterior Differential Systems}\label{SSec Jets}

In \S\ref{Sec EDS}, we took for granted that a system of differential equations can be traded for an exterior differential system. Here, we explain how this trade is effected, following \textcite[\S\S 1.3, 1.10]{IveyLandsberg2016}. The strategy has three steps \parencite[p.\ 9]{IveyLandsberg2016}:
\begin{enumerate}
\item One passes to a space on which the derivatives of the fields are  represented by additional, independent coordinates.
\item One reads the differential equations as ordinary equations among these coordinates, which pick out a subset $\Sigma$ of the larger space.
\item One singles out the submanifolds of $\Sigma$ along which the coordinates that are meant to be derivatives really are the derivatives of the field coordinates. This is accomplished by demanding that certain differential forms vanish, and this is where exterior differential systems enter.
\end{enumerate}

This appendix is structured as follows. In \S\S\ref{sec:jets} and \ref{sec:contactsystems} we introduce jets and contact systems, respectively. Then, in \S\ref{sec:fromdifferentialtoEDS}, we show how to bridge the gap from differential equations to EDS. In \S\ref{sec:example}, we illustrate with an example (the same example used in the main text above), and in \S\ref{sec:economical} we close with a discussion of some more economical representations of differential equations via EDS.

\subsection{Jets}\label{sec:jets}

Let $X$ be the spacetime manifold, of dimension $d$ and with local coordinates $x^\mu$, and let the fields take values in a manifold with local coordinates $u^a$, so that a field configuration is locally a map $x\mapsto u(x)$.\footnote{This is the setting of \S\ref{Sec FF Heuristically}, where spacetime was denoted by $M$; we write $X$ here because $M$ is reserved in \S\ref{Sec EDS} for the manifold that carries the exterior differential system. More generally, fields are sections of a fibre bundle over $X$; everything below is local and applies unchanged \parencite{Saunders1989}.} Two field configurations have the same \emph{$k$-jet} at a point of $X$ if their values and all their partial derivatives up to order $k$ agree there; this condition does not depend on the choice of coordinates. The space $J^k$ of all $k$-jets is a manifold with coordinates
\begin{equation}
(x^\mu,\,u^a,\,u^a_I),\qquad 1\le |I|\le k, \label{A:coords}
\end{equation}
where $I$ is a symmetric multi-index and $u^a_I$ stands for the partial derivative $\partial_I u^a$. On $J^k$ itself, however, the $u^a_I$ are coordinates like any others. Every field configuration $u$ defines a $d$-dimensional submanifold of $J^k$, its \emph{$k$-graph}
\begin{equation}
j^k u:\; x\longmapsto \bigl(x^\mu,\,u^a(x),\,\partial_I u^a(x)\bigr),
\end{equation}
but most $d$-dimensional submanifolds of $J^k$ are not of this form.

\subsection{Contact Systems}\label{sec:contactsystems}

The $d$-dimensional submanifolds of $J^k$ that are of this form are picked out by an exterior differential system. Consider on $J^k$ the \emph{contact forms} $\theta^a_I$ and the $d$-form $\Omega$,
\begin{equation}
\theta^a_I = du^a_I - u^a_{I\mu}\,dx^\mu \quad (0\le |I|<k),
\qquad \Omega = dx^1\wedge\dots\wedge dx^d , \label{A:contact}
\end{equation}
where $\theta^a=du^a-u^a_\mu dx^\mu$ for $|I|=0$, and let $\mathcal{I}$ be the differential ideal generated by the contact forms. A $d$-dimensional integral manifold $f:N\to J^k$ of $\mathcal{I}$ that satisfies the \emph{independence condition} $f^*\Omega\neq0$ is precisely the $k$-graph of a field configuration \parencite[p.\ 33]{IveyLandsberg2016}. Indeed, $f^*\Omega\neq0$ tells us that the $x^\mu$ can be used as coordinates on $N$, so that along $N$ all the remaining coordinates become functions of $x$. The vanishing of $\theta^a$ then reads $du^a=u^a_\mu dx^\mu$, i.e., $u^a_\mu=\partial_\mu u^a$, and the vanishing of the remaining contact forms identifies the higher jet coordinates with the higher derivatives in the same way. The pair $(\mathcal{I},\Omega)$ is called the \emph{contact system} on $J^k$. The role of $\Omega$ is to declare which variables are the independent ones.

\subsection{From Differential Equations to Exterior Differential Systems}\label{sec:fromdifferentialtoEDS}

Now let a system of differential equations of order $k$ be given by
\begin{equation}
F^A\bigl(x^\mu,\,u^a,\,\partial_I u^a\bigr)=0 . \label{A:pde}
\end{equation}
Replacing the derivatives by jet coordinates turns \eqref{A:pde} into equations $F^A(x^\mu,u^a,u^a_I)=0$ on $J^k$, which we assume to define a closed embedded submanifold $\Sigma\subseteq J^k$. A field configuration solves \eqref{A:pde} just in case its $k$-graph lies in $\Sigma$. Combining this with what we said in the previous section, we see that the solutions of \eqref{A:pde} are, locally, the $d$-dimensional integral manifolds of the contact system pulled back to $\Sigma$ that satisfy the independence condition  \parencite[p.\ 33]{IveyLandsberg2016}. 
This is the sense in which an exterior differential system ``faithfully represents'' a system of differential equations (\S\ref{SSec Ideal}). The manifold $M$ of \S\ref{Sec EDS} is $\Sigma$, and the ideal of \S\ref{Sec EDS} is the pull-back of $\mathcal{I}$ to $\Sigma$. The only addition to the framework of \S\ref{Sec EDS} is the independence condition \parencite[Definitions~1.10.1--1.10.3]{IveyLandsberg2016}: among the integral manifolds we retain those of dimension $d$ on which $\Omega\neq0$, and among the integral elements those $d$-dimensional $E$ with $\Omega_E\neq0$. \edit{The integral flags and Cartan characters of \S\ref{SSec Characters} are computed for integral elements of this kind, so that the characters are $s_0,\dots,s_d$ and the functions that they count are functions of at most $d$ variables.}

\subsection{Example}\label{sec:example}

Let us now illustrate this formalism by returning to our  example from \S\ref{SSec Ideal}. For the two ordinary differential equations \eqref{Eqn ODEs} we have $d=1$ and $k=1$, and $J^1$ has coordinates $(x,y,z,p,q)$, with $p$ and $q$ standing for $dy/dx$ and $dz/dx$. The contact system is generated by $dy-p\,dx$ and $dz-q\,dx$, with $\Omega=dx$. The equations \eqref{Eqn ODEs} become \edit{$p=F(x,y,z)$ and $q=G(x,y,z)$, which define a three-dimensional submanifold}
$\Sigma\subset J^1$ on which $(x,y,z)$ serve as coordinates, so that $\Sigma\cong\mathbb{R}^3$. Pulled back to $\Sigma$, the two contact forms become $dy-F\,dx$ and $dz-G\,dx$. These are exactly the forms $\theta_1$ and $\theta_2$ of \eqref{Eqn OneForms}, 
which we there wrote down directly.

\subsection{More Economical Representations}\label{sec:economical}

The exterior differential systems of \S\ref{Sec Rigorously} are not all literally of the above form: it is often convenient to work on a jet space of lower order than the equations, and to encode the equations in differential forms of higher degree instead of in a submanifold. Take a second-order equation for a single field $u$ that is linear in the second derivatives, $A^{\mu\nu}\partial_\mu\partial_\nu u+B=0$, where $A^{\mu\nu}$ and $B$ may depend on $x^\mu$, $u$, and $\partial_\mu u$. On $J^1$, with coordinates $(x^\mu,u,u_\mu)$ and contact form $\theta=du-u_\mu dx^\mu$, consider the $d$-form
\begin{equation}
\psi = A^{\mu\nu}\,du_\mu\wedge\Omega_\nu + B\,\Omega,
\qquad \Omega_\nu=\iota_{\partial_\nu}\Omega . \label{A:psi}
\end{equation}
Along the $1$-graph of a field configuration, $du_\mu$ pulls back to $\partial_\mu\partial_\lambda u\,dx^\lambda$, and since $dx^\lambda\wedge\Omega_\nu=\delta^\lambda_\nu\,\Omega$, we find
\begin{equation}
(j^1u)^*\psi=\bigl(A^{\mu\nu}\partial_\mu\partial_\nu u+B\bigr)\,\Omega .
\end{equation}
Hence the $d$-dimensional integral manifolds of the differential ideal generated by $\theta$ and $\psi$ that satisfy $\Omega\neq0$ are exactly the $1$-graphs of solutions: $\theta$ makes the $u_\mu$ into derivatives, and $\psi$ imposes the equation. For the heat equation, with coordinates $(t,x,\varphi,\varphi_t,\varphi_x)$ and $\Omega=dt\wedge dx$, \eqref{A:psi} gives $\psi=\varphi_t\,dt\wedge dx+d\varphi_x\wedge dt$, which is the system of \S\ref{SSec Heat-Rig}; 
the four-form of \S\ref{SSect Wave-Rig} arises from the wave equation in the same way. 
Similarly, where first-order field equations can be written as the vanishing of exterior derivatives, as with $dF=0$ and $d\star F=0$ in \S\ref{SSec NoGauge}, 
they define a differential ideal directly on the space with coordinates $(x^\mu,u^a)$, and no jet coordinates are needed at all.

Such a representation and the standard one on $\Sigma\subseteq J^k$ have the same solutions, but they are different exterior differential systems, and their Cartan characters needn't coincide. For the heat equation, the system on $J^1$ has characters $(1,2,0)$ (\S\ref{SSec Heat-Rig}), whereas the standard system on the seven-dimensional $\Sigma\subset J^2$ has characters $(3,2,0)$. What the two share is the last non-zero character and its index, which is all that the functional freedom $\infty^{2\infty^1}$ depends upon \edit{(see \S\ref{SSec Characters})}.

\end{appendix}

\printbibliography

\end{document}